\documentclass[11pt,a4paper]{article}

\usepackage[T1]{fontenc}
\usepackage[utf8]{inputenc}
\usepackage{lmodern}
\usepackage{microtype}

\usepackage{amsmath,amssymb,amsthm,mathtools}
\usepackage{bm}
\usepackage{mathrsfs}
\usepackage{graphicx}
\usepackage{booktabs}
\usepackage{array}

\numberwithin{equation}{section}

\usepackage[a4paper,margin=27mm]{geometry}
\usepackage{setspace}
\allowdisplaybreaks

\usepackage{cite}

\usepackage{xcolor}
\usepackage[colorlinks=true,linkcolor=blue,citecolor=blue,urlcolor=blue]{hyperref}
\usepackage[nameinlink,noabbrev]{cleveref}
\hypersetup{
  bookmarksnumbered=true,
  pdftitle={One dual screening, two Virasoro families: DOZZ pole pinching and the quantum Liouville four-point residue},
  pdfauthor={Marcin R. Piatek},
  pdfsubject={Liouville conformal field theory, DOZZ pole pinching, celestial amplitudes},
  pdfkeywords={Liouville theory, DOZZ formula, Virasoro conformal blocks, celestial amplitudes}
}

\usepackage{enumitem}
\setlist{nosep}
\usepackage{booktabs}
\usepackage{array}
\newcolumntype{P}[1]{>{\raggedright\arraybackslash}p{#1}}

\newcommand{\Res}{\mathrm{Res}}
\newcommand{\dif}{\mathrm{d}}
\newcommand{\im}{\mathrm{i}}
\newcommand{\e}{\mathrm{e}}

\newcommand{\Kcal}{\mathcal K}

\newcommand{\Fcal}{\mathcal F}

\newcommand{\order}[1]{\mathcal O\!\left(#1\right)}
\newcommand{\abs}[1]{\left|#1\right|}

\newcommand{\dd}{\,\dif}
\newcommand{\ii}{\im}

\newcommand{\cL}{c_{\mathrm L}}
\newcommand{\eps}{\varepsilon}

\newcommand{\Ree}{\operatorname{Re}}
\newcommand{\mathbfit}[1]{\bm{#1}}

\theoremstyle{plain}
\newtheorem{theorem}{Theorem}[section]
\newtheorem{proposition}[theorem]{Proposition}
\newtheorem{lemma}[theorem]{Lemma}

\theoremstyle{definition}

\theoremstyle{remark}
\newtheorem{remark}[theorem]{Remark}

\title{\bf
One dual screening, two Virasoro families:\\[5pt]
\large DOZZ pole pinching and the quantum Liouville four-point residue
}

\author{\sf 
Marcin R.~Pi\k{a}tek
\\[4pt]
\small Institute of Physics, University of Szczecin,\\
\small Wielkopolska 15, 70--451 Szczecin, Poland\\[4pt]
\small E-mail: \texttt{marcin.piatek@usz.edu.pl}\\
}
\date{}

\begin{document}
\maketitle

\begin{abstract}
We derive the two-family structure of the one-screening
Liouville four-point function underlying the celestial
construction of Stieberger, Taylor and Zhu (STZ) from
the exact quantum Liouville theory. We analytically
continue the continuous-spectrum representation to
the one-dual-screening divisor
$\sum_i\alpha_i=Q-b^{-1}=b$. For irrational $b^2$
and generic external weights, two inequivalent
reflection orbits of pairs of DOZZ poles pinch the
internal-momentum contour, with limiting representatives
$\alpha=b\sigma$ and $\alpha=b(1-\sigma)$. Evaluating
the local residues, including the reflection amplitude
in the shadow contribution, gives the exact residue
coefficients $-\widetilde\mu C_\Delta$ and
$-\widetilde\mu C_{\widetilde\Delta}$.

Independently, the zero-mode residue admits a
Coulomb-gas representation with a single integrated
dual screening insertion $V_{1/b}$. Its holomorphic
screening differential has two independent chiral
periods, which are Gauss hypergeometric functions.
After restoring the external kinematic prefactor,
these periods become exact finite-$b$ Virasoro
conformal blocks with complementary internal weights
$h_\sigma=\sigma+b^2\sigma(1-\sigma)$ and
$h_{1-\sigma}=1-\sigma+b^2\sigma(1-\sigma)$.
Their single-valued pairing is fixed by the monodromy
problem and the absolute normalization of the complex
screening integral, reproducing the same STZ
coefficients. In the limit $b\to0$, the Virasoro
blocks reduce to the two global conformal blocks
of the STZ decomposition.

Our result concerns the singular coefficient at the
selected screening divisor, rather than the full
analytically continued correlator. The deformed
continuous-spectrum contour and other, generically
regular, discrete contributions remain part of the
full answer. The internal momenta appearing in the
two families arise as residues and do not represent
additional normalizable states of Liouville theory.
\end{abstract}

\newpage
\tableofcontents

\section{Introduction}
\label{sec:intro}
Celestial amplitudes are obtained by Mellin transforming
scattering amplitudes with respect to the external energies.
The Lorentz group then acts as the global conformal group
on the celestial sphere, and momentum-space singularities
are reorganized into conformal data
\cite{CheungDeLaFuenteSundrum,PasterskiShao,
PasterskiShaoStrominger,PasterskiReview,SAGEXCelestial}.
In a particular dilaton-background construction,
Stieberger, Taylor and Zhu (STZ) identified the scalar
part of a four-gluon MHV (maximally helicity-violating)
amplitude with a Liouville four-point quantity whose
one-screening representation\footnote{A
\emph{screening representation} is a free-field
representation in which a dimension-one Liouville
vertex is integrated over its insertion point. The
integrated vertex supplies the charge required by
the Liouville zero-mode condition while preserving
Virasoro symmetry. In the present construction the
inserted vertex is $V_{1/b}$. Screening integrals
and their contour representations are part of the
Coulomb-gas formalism
\cite{DF1,DF2,GoulianLi}.} admits a decomposition into
two celestial conformal families, one of which is the
shadow of the other\footnote{For a two-dimensional
global conformal representation with scalar weights
$(h,\bar h)$, the shadow representation has weights
$(1-h,1-\bar h)$. In the STZ one-screening decomposition
the two internal weights are therefore $\sigma$ and
$1-\sigma$; the shadow partner is not the
complex-conjugate block.} \cite{STZ}. Both terms are
required: they are the two independent chiral periods\footnote{
A \emph{chiral period} is an integral of the
holomorphic part of a multivalued screening integrand
over an independent integration cycle in the punctured
screening-position plane. Because the integrand is
multivalued, the branch choice and the cycle are part
of the definition. A basis of such periods gives a
basis of holomorphic conformal block solutions.}
required to represent the single-valued two-dimensional
screening integral.

A natural question is whether this two-family
decomposition is merely a property of the classical,
large-central-charge limit or whether it has an origin
in the exact quantum Liouville theory. The latter is a
non-rational conformal field theory with a continuous
spectrum of Virasoro representations, whose bootstrap
and operator structure are reviewed in
\cite{TeschnerReview}. The question is particularly
sharp at the one-screening resonance\footnote{Here
\emph{resonance} means a pole of the Liouville
correlation function as a function of the sum of
external charges. It originates in the integral over
the constant (zero) mode of the Liouville field.
At the condition below, the residue of that pole is
represented by one integrated screening insertion.
The zero-mode treatment of Liouville correlation
functions and the resulting screening representation
are discussed in \cite{GoulianLi}. The term does
not refer to an additional normalizable state or
to a resonance in the scattering spectrum.}
associated with one dual screening\footnote{Liouville
theory has two dimension-one screening vertices,
$V_b$ and $V_{1/b}$, exchanged by
$b\leftrightarrow b^{-1}$. The term
\emph{dual screening} specifies that the insertion
here is $V_{1/b}$, rather than the usual $V_b$
screening \cite{TeschnerReview}.}. With the standard
Liouville parametrization
\begin{equation}
 Q=b+b^{-1},\qquad \cL=1+6Q^2,\qquad
 h_\alpha=\alpha(Q-\alpha),
 \label{eq:Liouville-data}
\end{equation}
the one-dual-screening condition is
\begin{equation}
 \sum_{i=1}^4\alpha_i=Q-b^{-1}=b.
 \label{eq:one-screen-resonance}
\end{equation}
For light external momenta $\alpha_i=bs_i$, it becomes
the STZ constraint $\sum_i s_i=1$.

The purpose of this paper is to derive the two-family
structure directly from the meromorphic structure\footnote{
A function is \emph{meromorphic} in the external momenta
if it is holomorphic except for isolated poles. Here
the DOZZ constants supply this meromorphic dependence.
Continuing the external momenta can move their poles
across the spectral contour, in which case the contour
must be deformed and the crossed-pole residues included.}
of the exact quantum four-point function. We begin with
the standard $s$-channel spectral representation,
whose integrand is the product of two DOZZ structure
constants \cite{DO,ZZ,TeschnerReview} and a Virasoro
conformal block. The structure of Virasoro
representations and conformal blocks follows from
the standard conformal Ward identities
\cite{BPZ}. The continuous Liouville spectrum and
the corresponding decomposition of correlation
functions are reviewed in \cite{TeschnerReview};
the associated fusion transformations are discussed
in \cite{PonsotTeschner}. When the four external
momenta are continued to the light one-screening
divisor, two inequivalent reflection orbits\footnote{
A \emph{reflection orbit} is the set of pole locations
related by the Liouville reflection $\alpha\mapsto Q-\alpha$.
The two reflected momenta have the same conformal
weight, $h_\alpha=h_{Q-\alpha}$, and therefore describe
the same intermediate Virasoro representation.}
of poles pinch\footnote{A contour \emph{pinch} occurs
when two poles approach the integration contour from
opposite sides. As their separation tends to zero,
no local deformation can keep the contour between
them; the resulting integral develops a singular
term proportional to the inverse pole separation.}
the internal-momentum contour. Such contour
deformations and the associated residues are an
essential part of the analytic continuation of
Liouville correlation functions \cite{HMW}. Their
representatives approach
\begin{equation}
 \alpha_\sigma=b\sigma,
 \qquad
 \alpha_{1-\sigma}=b(1-\sigma),
 \label{eq:two-internal-momenta}
\end{equation}
where $\sigma=s_3+s_4=1-s_1-s_2$. We compute the
corresponding residues using the exact DOZZ formula
and the Liouville reflection relation. The resulting
coefficient is the sum of two simple-pole contributions,
with weights proportional to the two STZ coefficients
$C_\Delta$ and $C_{\widetilde\Delta}$.

A second, independent derivation comes from the
zero-mode residue of the Liouville path integral
\cite{GoulianLi}. At the resonance
\eqref{eq:one-screen-resonance}, the residue is
represented by a single integrated $V_{1/b}$ screening
operator. Since $h_{1/b}=1$, its chiral periods define
Virasoro conformal blocks. This construction uses the
standard Coulomb-gas screening formalism
\cite{DF1,DF2, GoulianLi} together with the Virasoro Ward
identities \cite{BPZ}. We evaluate two independent
periods explicitly and obtain finite-$b$
hypergeometric expressions. The external and internal
dimensions are fixed by the Coulomb-gas charges.\footnote{
The \emph{Coulomb-gas} representation
rewrites a conformal field theory correlator using
a free scalar with background charge, supplemented
by integrated dimension-one screening vertices.
Charge-neutrality conditions determine how many
screening insertions are required.} The resulting
functions reproduce the corresponding Virasoro
blocks to all descendant levels. Their
monodromy-invariant pairing\footnote{A
\emph{monodromy-invariant pairing} is a linear
combination of products of holomorphic and
antiholomorphic solutions that is unchanged when
the cross-ratio is analytically continued around
its singular points $0$, $1$, and $\infty$. This
invariance is what makes the resulting two-dimensional
correlator single-valued.} is precisely the two-term
decomposition required by single-valuedness of the
screening integral.

The main result is therefore not that the full
quantum Liouville four-point function is a sum of
only two blocks. Rather, the coefficient of its
simple pole at the analytically continued
one-screening divisor is exactly a two-family
object. The continuous Liouville spectrum remains
the physical Hilbert-space spectrum; the light
momenta in \eqref{eq:two-internal-momenta} occur
as residues generated by contour continuation.
This distinction is essential and will be maintained
throughout.

The present analysis also clarifies its relation
to a companion study of the fixed-weight continuation
of a selected celestial Liouville conformal family
\cite{Companion}.\footnote{A
\emph{fixed-weight trajectory} keeps the chosen
external and internal conformal weights constant
as $b$ varies. This differs from the
resonance-preserving trajectory used here, where
the Liouville momenta are kept in the form
$\alpha_i=bs_i$ and the conformal weights
consequently vary with $b$.} Along the fixed-weight
trajectory, the internal and external conformal
weights are held fixed while $b$ is varied, so
the path generally leaves the exact screening
divisor. Here we instead preserve the resonance
$\sum_i s_i=1$ and follow the exact screening
residue. The internal Liouville momenta consequently
move with $b$, as in \eqref{eq:two-internal-momenta}.
These are different continuations of the same
classical data; neither should be substituted
for the other.

The paper is organized as follows. In section
\ref{sec:setup} we fix conventions and the
STZ kinematics. In section \ref{sec:spectral} we state
the quantum spectral representation and its
analytic continuation. In section \ref{sec:poles} we
identify the two pinching orbits. In section
\ref{sec:residues} we evaluate the exact DOZZ
residues and prove the spectral-pinch formula.
In section \ref{sec:screening} we derive the
one-screening representation and its two periods.
In section \ref{sec:blocks} we establish their finite-$b$
Virasoro-block interpretation and perform
low-level checks. In section \ref{sec:monodromy} we
derive the monodromy-invariant pairing and recover
the STZ decomposition in the large-central-charge
limit. Finally, section \ref{sec:discussion} discusses
the relation to fixed-weight continuation, the
celestial three-gluon construction, and the scope
of the result. The paper concludes in section
\ref{sec:conclusions}. Technical details are
collected in appendices~\ref{app:dozz}, \ref{app:periods}
and \ref{app:monodromy}.

\section{Conventions and the charge condition}
\label{sec:setup}

\subsection{Liouville conventions}

We use Liouville primary fields
\begin{equation}
 V_\alpha(z,\bar z)=\e^{2\alpha\phi(z,\bar z)},
 \qquad h_\alpha=\bar h_\alpha=\alpha(Q-\alpha),
 \qquad Q=b+b^{-1}.
 \label{eq:Valpha}
\end{equation}
The central charge is $\cL=1+6Q^2$. The special function $\Upsilon_b(x)$ is normalized by the standard DOZZ convention and obeys
\begin{align}
 \Upsilon_b(Q-x)&=\Upsilon_b(x),\label{eq:ups-reflection}\\
 \Upsilon_b(x+b)&=\gamma(bx)b^{1-2bx}\Upsilon_b(x),\label{eq:ups-b-shift}\\
 \Upsilon_b(x+b^{-1})&=\gamma(x/b)b^{-1+2x/b}\Upsilon_b(x),\label{eq:ups-dual-shift}
\end{align}
where $\gamma(x)=\Gamma(x)/\Gamma(1-x)$. Its zeros are simple and lie at
\begin{equation}
 x=-mb-nb^{-1},\qquad x=Q+mb+nb^{-1},
 \qquad m,n\in\mathbb Z_{\geq0}.
 \label{eq:ups-zero-lattice}
\end{equation}
We assume $b>0$ and, except where stated otherwise, $b^2\notin\mathbb Q$ so that distinct zero-lattice points do not coincide 
accidentally.

The Dorn--Otto--Zamolodchikov--Zamolodchikov (DOZZ) three-point structure constant is given by \cite{DO,ZZ,TeschnerReview}
\begin{eqnarray}
\label{DOZZmain}
C(\alpha_1, \alpha_2, \alpha_3)
&=&
\left[\pi\mu\gamma(b^2)b^{2-2b^2}\right]^{(Q-\alpha_1-\alpha_2-\alpha_3)/b} \times\nonumber
\\[5pt]
&&\hspace{-60pt}\frac{\Upsilon_b'(0)\Upsilon_{b}(2\alpha_1)\Upsilon_{b}(2\alpha_2)\Upsilon_{b}(2\alpha_3)}
{\Upsilon_{b}(\sum_{i} \alpha_i - Q)\Upsilon_{b}(\alpha_1 + \alpha_2 -
\alpha_3) \Upsilon_{b}(\alpha_2 + \alpha_3 - \alpha_1)\Upsilon_{b}(\alpha_3
+\alpha_1-\alpha_2)}.
\end{eqnarray}
Our normalization of the cosmological constants is the one in which the dual constant $\widetilde\mu$ is related to $\mu$ by
\begin{equation}
 \pi\widetilde\mu\,\gamma(b^{-2})
 =\bigl[\pi\mu\gamma(b^2)\bigr]^{b^{-2}}.
 \label{eq:dual-mu}
\end{equation}
The exact DOZZ expression in the light parametrization $\alpha_i=b\rho_i$ is recalled in 
appendix~\ref{app:dozz}.\footnote{
The perturbative relation between the exact Liouville
three-point function and its small-coupling expansion
was studied by Thorn \cite{Thorn}; a systematic
small-$b$ expansion in the light-operator regime
was developed in \cite{OurDOZZ}.} We keep the 
dual cosmological constant explicit because the resonance under consideration is generated by the dual screening $V_{1/b}$.

We define the reflection amplitude $R_b(\alpha)$ by
\begin{equation}
 V_\alpha=R_b(\alpha)V_{Q-\alpha},
 \qquad
 C(\alpha_1,\alpha_2,\alpha)
 =R_b(\alpha)C(\alpha_1,\alpha_2,Q-\alpha).
 \label{eq:reflection-convention}
\end{equation}
The precise expression for $R_b$ depends on the normalization of the two-point function; the convention in 
equation (\ref{eq:reflection-convention}) is the one used below. 
The reflection amplitude will cancel from the final shadow residue.

\subsection{Light MHV weights and the one-screening divisor}
For the MHV configuration with helicities $(-,-,+,+)$, let us introduce the STZ scalar weights
\begin{equation}
 s_1=\frac{1+\ii\nu_1}{2},\qquad
 s_2=\frac{1+\ii\nu_2}{2},\qquad
 s_3=\frac{\ii\nu_3}{2},\qquad
 s_4=\frac{\ii\nu_4}{2},
 \qquad \sum_{i=1}^4\nu_i=0.
 \label{eq:MHV-s}
\end{equation}
Here $\nu_i$ are the real Mellin labels; they are not helicities. It follows that
\begin{equation}
 \sum_{i=1}^4s_i=1.
 \label{eq:s-sum}
\end{equation}
We define
\begin{equation}
 \sigma=s_3+s_4=1-s_1-s_2,
 \qquad s_{12}=s_1-s_2,
 \qquad s_{34}=s_3-s_4.
 \label{eq:sigma-def}
\end{equation}
The light Liouville momenta and their corresponding conformal weights are given by
\begin{equation}
 \alpha_i=bs_i,
 \qquad h_i=s_i+b^2s_i(1-s_i).
 \label{eq:external-weights}
\end{equation}
The sum of the four momenta is $b$, and hence the Liouville zero-mode resonance condition \eqref{eq:one-screen-resonance} is satisfied exactly for every $b$.

We will initially take the $s_i$ in a convergence domain such as
\begin{equation}
 0<\Ree s_i<\frac12,
 \qquad \sum_i s_i=1,
 \label{eq:convergence-domain}
\end{equation}
and then extend the results meromorphically to the physical MHV values \eqref{eq:MHV-s}. The formulas are symmetric under analytic continuation in the $s_i$ away from their poles.

The two internal momenta of interest are
\begin{equation}
 \alpha_\sigma=b\sigma,
 \qquad \alpha_{1-\sigma}=b(1-\sigma).
 \label{eq:internal-reps}
\end{equation}
Their conformal weights are
\begin{align}
 h_\sigma&=\alpha_\sigma(Q-\alpha_\sigma)
 =\sigma+b^2\sigma(1-\sigma),\label{eq:h-primary}\\
 h_{1-\sigma}&=\alpha_{1-\sigma}(Q-\alpha_{1-\sigma})
 =1-\sigma+b^2\sigma(1-\sigma).\label{eq:h-shadow}
\end{align}
At $b=0$ these reduce to the two global weights $\sigma$ and $1-\sigma$ found by STZ.

\section{The quantum Liouville four-point function}
\label{sec:spectral}

\subsection{Continuous-spectrum sewing}

For normalizable Liouville external states, 
the $s$-channel four-point function has the standard continuous-spectrum representation
\begin{align}
 G_b(\alpha_i;x,\bar x)
 ={}&\frac12\int_{-\infty}^{\infty}\frac{\dd P}{2\pi}
 C\!\left(\alpha_1,\alpha_2,\frac Q2+\ii P\right)
 C\!\left(\alpha_3,\alpha_4,\frac Q2-\ii P\right)
 \nonumber\\[-2pt]
 &\hspace{25mm}\times
 \Fcal_{\cL,\,Q/2+\ii P}(x)
 \Fcal_{\cL,\,Q/2+\ii P}(\bar x).
 \label{eq:spectral-representation}
\end{align}
The factor $1/2$ avoids double counting the reflected representations labelled by $P$ and $-P$. Equivalently, for normalizable 
external states the integral may be restricted to $P\geq0$ with measure $\dd P/(2\pi)$. This is the normalization associated with 
the DOZZ structure constants and the Liouville two-point function used by Harlow, Maltz and Witten \cite{HMW}. In particular, it 
is their full-line sewing formula with the same reflected intermediate momentum in the second three-point coefficient.

Setting $\alpha=Q/2+\ii P$, we write the full-line representation as
\begin{equation}
 G_b=\frac12\int_{\mathcal C_0}\frac{\dd\alpha}{2\pi\ii}\,
 C(\alpha_1,\alpha_2,\alpha)
 C(Q-\alpha,\alpha_3,\alpha_4)
 \Fcal_{\cL,\alpha}(x)\Fcal_{\cL,\alpha}(\bar x),
 \qquad
 \mathcal C_0=\frac Q2+\ii\mathbb R.
 \label{eq:alpha-contour}
\end{equation}
The contour is oriented upwards. The integrand is invariant under the reflection $\alpha\mapsto Q-\alpha$. Indeed, our convention (\ref{eq:reflection-convention}) gives
\begin{equation}
 C(\alpha_1,\alpha_2,Q-\alpha)C(\alpha,\alpha_3,\alpha_4)
 =C(\alpha_1,\alpha_2,\alpha)C(Q-\alpha,\alpha_3,\alpha_4),
 \label{eq:integrand-reflection}
\end{equation}
while $h_\alpha=h_{Q-\alpha}$ leaves the Virasoro block unchanged. Thus the full-line formula with its factor $1/2$ is 
equivalent to the half-line formula. The antiholomorphic block is obtained by replacing $x$ with $\bar x$ while keeping the same 
analytically continued external parameters.

The representation \eqref{eq:spectral-representation} is initially defined for normalizable external momenta on the principal 
line $\alpha_i=Q/2+\ii P_i$, with real $P_i$. The light momenta $\alpha_i=bs_i$ lie outside this normalizable spectrum. Their 
correlators are defined by meromorphic continuation in the external momenta. Under this continuation poles of the DOZZ factors 
may cross the integration contour. The continued correlator is then represented by a deformed contour together with the residues 
of the crossed poles. This is the analytic-continuation mechanism described in \cite{HMW}.

We emphasize that the physical Liouville Hilbert space remains the continuous direct integral over $\alpha=Q/2+\ii P$. The light 
internal momenta identified below are not new normalizable states. They occur as discrete residues in an analytically continued 
correlation function.

\subsection{The local analytic-continuation problem}

\begin{figure}[!t]
    \centering
    \includegraphics[width=1.0\textwidth]
    {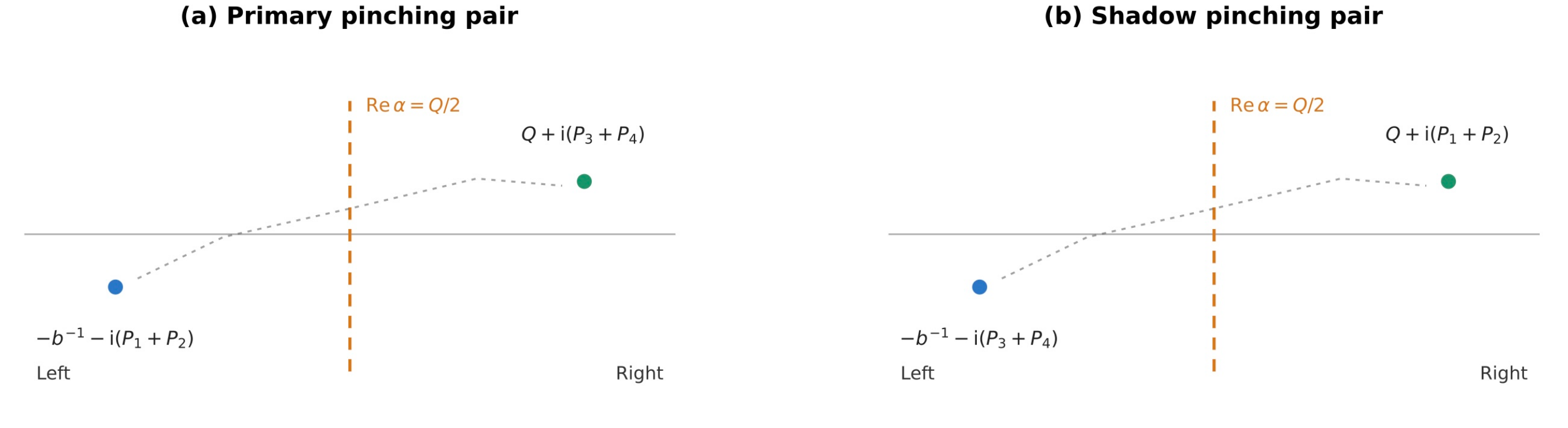}
    \caption{Initial positions of the selected primary and
    shadow poles relative to the principal contour.}
    \label{fig:primary-shadow-pole-positions}
\end{figure}

We approach the one-screening divisor\footnote{As can be inferred from the main text, the term
one-screening resonance divisor refers to the codimension-one
locus in Liouville momentum space on which the zero-mode
neutrality condition is saturated by a single integrated
dual screening operator $V_{1/b}$. For a four-point function,
this condition reads
$\sum_{i=1}^{4}\alpha_i=Q-b^{-1}=b$, or equivalently
$\sum_{i=1}^{4}s_i=1$ in the light parametrization
$\alpha_i=bs_i$. The analytically continued correlator
has a pole on this divisor, whose residue is given by
the one-screening integral.}
by varying one external momentum, say
\begin{equation}
 \alpha_4=bs_4+\eps,
 \qquad
 \alpha_1=bs_1,\quad \alpha_2=bs_2,\quad \alpha_3=bs_3,
 \label{eq:epsilon-path}
\end{equation}
so that
\begin{equation}
 \sum_{i=1}^4\alpha_i=b+\eps.
 \label{eq:total-eps}
\end{equation}
The parameter $\eps$ is a displacement in Liouville-momentum space. We take $\eps\to0$ after analytic continuation. To specify 
the contour germ relevant to our result, we start from normalizable external momenta $\alpha_i^{(0)}=Q/2+\ii P_i$ and continue 
them along a generic path in complex external-momentum space to the light values in eqs.~(\ref{eq:epsilon-path}). 
At the starting point, the selected primary poles lie at
\begin{equation}
 p_L^{(\sigma)}(0)=-b^{-1}-\ii(P_1+P_2),
 \qquad
 p_R^{(\sigma)}(0)=Q+\ii(P_3+P_4),
 \label{eq:initial-primary-sides}
\end{equation}
while the selected shadow poles lie at
\begin{equation}
 p_R^{(1-\sigma)}(0)=Q+\ii(P_1+P_2),
 \qquad
 p_L^{(1-\sigma)}(0)=-b^{-1}-\ii(P_3+P_4).
 \label{eq:initial-shadow-sides}
\end{equation}
Thus, in each selected pair, one pole starts to the left and the other to the right of the principal contour 
$\Re\alpha=Q/2$ (see~\cref{fig:primary-shadow-pole-positions}). 
We transport the contour continuously so that it continues to separate the two members of each selected pair. 
Since the full-line integrand is invariant under
$\alpha\mapsto Q-\alpha$, the contour deformation is chosen
to respect this reflection symmetry. In particular, the
deformations around the selected poles are accompanied by
the corresponding deformations around their reflected
images in the full DOZZ pole lattice. This preserves the
equivalence between the full-line formula with its factor
$1/2$ and the half-line formula.
A generic continuation path can be chosen to avoid simultaneous crossings involving unrelated pole families, although 
constructing and classifying a global path is a separate problem. Poles that cross the contour individually can generate 
additional discrete terms. They must be retained in the full continued correlator.

The meromorphic integrand contains the DOZZ pole families listed in section \ref{sec:poles} 
and the fixed Kac poles of the Virasoro 
block. Some DOZZ poles can have coincident positions on the divisor $\eps=0$. Such a coincidence produces a pinch only if the two 
poles approach the transported contour from opposite sides. Coincident DOZZ poles that remain on the same side do not trap the 
contour and do not contribute to the coefficient of $\eps^{-1}$. The local result below is attached to the continuation class in 
which the two selected opposite-side pairs remain separated by the contour, no selected pinch point coincides with a Kac pole, 
and no additional opposite-side pinch occurs at $\eps=0$. We do not claim to determine the complete list of discrete residues 
generated along an arbitrary global continuation path.

\section{Pole geometry and the two pinching orbits}
\label{sec:poles}

\subsection{The DOZZ pole lattice}

For later use, write
\begin{equation}
 \lambda_{mn}:=mb+\frac nb,
 \qquad m,n\in\mathbb Z_{\geq0}.
 \label{eq:lambda-mn}
\end{equation}
The four denominator factors of the DOZZ constant are
\begin{equation}
 \begin{split}
 &\Upsilon_b(\alpha_1+\alpha_2+\alpha_3-Q),\qquad
 \Upsilon_b(\alpha_1+\alpha_2-\alpha_3),\\
 &\Upsilon_b(\alpha_2+\alpha_3-\alpha_1),\qquad
 \Upsilon_b(\alpha_3+\alpha_1-\alpha_2).
 \end{split}
 \label{eq:dozz-denominators}
\end{equation}
Together with both parts of the zero lattice (\ref{eq:ups-zero-lattice}), these factors generate the following four sum-type pole sequences of $C(\alpha_1,\alpha_2,\alpha)$, where $\alpha_{12}=\alpha_1+\alpha_2$:
\begin{equation}
 \begin{aligned}
 \alpha&=\alpha_{12}+\lambda_{mn},
 &\alpha&=Q-\alpha_{12}-\lambda_{mn},\\
 \alpha&=\alpha_{12}-Q-\lambda_{mn},
 &\alpha&=2Q-\alpha_{12}+\lambda_{mn}.
 \end{aligned}
 \label{eq:first-pole-families}
\end{equation}
The first row forms one reflection orbit under $\alpha\mapsto Q-\alpha$; the second row forms a second reflection orbit. The latter row comes from the zeros at $Q+\lambda_{mn}$ and must not be silently omitted when the full pole lattice is discussed.

For the second DOZZ factor $C(Q-\alpha,\alpha_3,\alpha_4)$, the corresponding four sum-type sequences are
\begin{equation}
 \begin{aligned}
 \alpha&=\alpha_{34}+\lambda_{mn},
 &\alpha&=Q-\alpha_{34}-\lambda_{mn},\\
 \alpha&=\alpha_{34}-Q-\lambda_{mn},
 &\alpha&=2Q-\alpha_{34}+\lambda_{mn},
 \end{aligned}
 \label{eq:second-pole-families}
\end{equation}
where $\alpha_{34}=\alpha_3+\alpha_4$. The two pair-difference denominator factors in the first coefficient generate the additional sequences
\begin{equation}
 \begin{aligned}
 \alpha&=\alpha_1-\alpha_2-\lambda_{mn},
 &\alpha&=Q+\alpha_1-\alpha_2+\lambda_{mn},\\
 \alpha&=\alpha_2-\alpha_1-\lambda_{mn},
 &\alpha&=Q+\alpha_2-\alpha_1+\lambda_{mn}.
 \end{aligned}
 \label{eq:first-difference-poles}
\end{equation}
For the second coefficient $C(Q-\alpha,\alpha_3,\alpha_4)$ they give
\begin{equation}
 \begin{aligned}
 \alpha&=\alpha_3-\alpha_4-\lambda_{mn},
 &\alpha&=Q+\alpha_3-\alpha_4+\lambda_{mn},\\
 \alpha&=\alpha_4-\alpha_3-\lambda_{mn},
 &\alpha&=Q+\alpha_4-\alpha_3+\lambda_{mn}.
 \end{aligned}
 \label{eq:second-difference-poles}
\end{equation}
For generic external momenta on the one-screening divisor,
a collision involving one of these difference families
requires an additional affine relation among the $s_i$.
Such collisions can therefore occur only on
lower-dimensional subloci and do not contribute to
the generic one-screening pinch considered here.

Along the trajectory specified by \eqref{eq:epsilon-path},
\begin{equation}
 \alpha_{12}=b(1-\sigma),
 \qquad
 \alpha_{34}=b\sigma+\eps.
 \label{eq:alpha12alpha34}
\end{equation}
Thus, the one-screening divisor is reached at $\eps=0$,
where $\alpha_{12}+\alpha_{34}=b=Q-b^{-1}$.

\subsection{Classification of opposite-side collisions}

At the normalizable starting point, the poles $\alpha_{12}+\lambda_{mn}$ and $\alpha_{34}+\lambda_{mn}$ lie to the right of $\mathcal C_0$, while their reflected partners $Q-\alpha_{12}-\lambda_{mn}$ and $Q-\alpha_{34}-\lambda_{mn}$ lie to the left. Consequently, the only possible pinches from the first reflection orbit arise from the two opposite-side pairings
\begin{equation}
 \begin{split}
 Q-\alpha_{12}-\lambda_{mn}
 &=\alpha_{34}+\lambda_{m'n'},\\
 \alpha_{12}+\lambda_{mn}
 &=Q-\alpha_{34}-\lambda_{m'n'}.
 \end{split}
 \label{eq:opposite-side-collisions}
\end{equation}
Both equations reduce to
\begin{equation}
 \alpha_{12}+\alpha_{34}
 =Q-\lambda_{mn}-\lambda_{m'n'}.
 \label{eq:collision-condition}
\end{equation}
At the one-screening divisor this requires
\begin{equation}
 \lambda_{mn}+\lambda_{m'n'}=Q-b=b^{-1}.
 \label{eq:lattice-sum-condition}
\end{equation}
For $b^2\notin\mathbb Q$, the equality
\begin{equation}
 (m+m')b+\frac{n+n'}b=\frac1b
\end{equation}
forces $m=m'=0$ and $n+n'=1$. Thus there are precisely two allocations of the dual shift $b^{-1}$ between the two DOZZ coefficients: $(n,n')=(1,0)$ and $(0,1)$. They give the two inequivalent pinching orbits described next, together with their reflected representatives on the full contour.

The second reflection orbit in equations 
(\ref{eq:first-pole-families}) and (\ref{eq:second-pole-families}) must also be checked. Among opposite-side 
cross-orbit pairings, some require the extra difference conditions $\alpha_{34}-\alpha_{12}=\pm(Q+\lambda_{mn}+\lambda_{m'n'})$, 
while others would require $\alpha_{12}+\alpha_{34}=3Q+\lambda_{mn}+\lambda_{m'n'}$ and are therefore incompatible with $
\alpha_{12}+\alpha_{34}=b$. The remaining coincidences that can occur on the one-screening divisor are same-side coincidences and 
do not trap the transported contour. For example,
\begin{equation}
 Q-\alpha_{12}-\lambda_{mn}
 =\alpha_{34}-Q-\lambda_{m'n'}
 \label{eq:same-side-collision}
\end{equation}
can be satisfied on $\alpha_{12}+\alpha_{34}=b$ when
\begin{equation}
 \lambda_{mn}-\lambda_{m'n'}=2Q-b=b+2b^{-1}.
\end{equation}
For instance, this is realized by $(m,n)=(1,2)$ and $(m',n')=(0,0)$. Both poles in equation
(\ref{eq:same-side-collision}) start to the 
left of $\mathcal C_0$; their reflected counterparts start to the right. These are same-side coincidences, not pinches, and the 
contour can be transported on the side that avoids them. They do not generate a $\eps^{-1}$ term. The pair-difference sequences 
(\ref{eq:first-difference-poles}) and (\ref{eq:second-difference-poles}) 
likewise require additional affine relations among the $s_i$ and are 
absent for generic external parameters.
\begin{figure}[!t]
    \centering
    \includegraphics[width=0.95\textwidth]{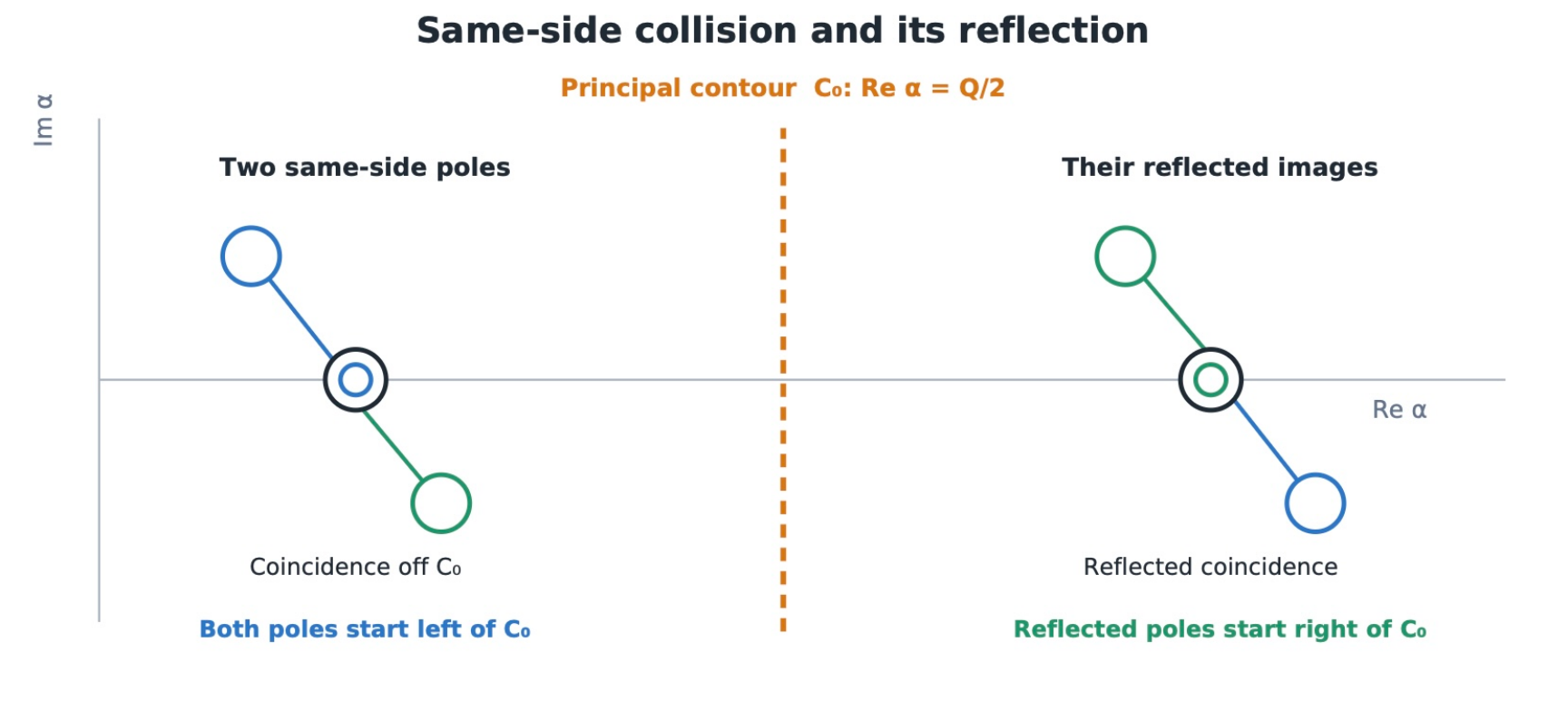}
    \caption{Schematic illustration of a same-side pole collision and its reflection under $\alpha\mapsto Q-\alpha$. Both poles collide away from the principal contour, while their reflected images collide on the opposite side. Such a coincidence does not trap the transported contour.}
    \label{fig:dozz-same-side-collision}
\end{figure}

There is one further meromorphic feature of the full integrand: a generic Virasoro block, considered as a function of its 
internal weight, has poles at the degenerate weights
\begin{equation}
 h_{r,s}^{\mathrm{Kac}}=\frac{Q^2-(rb+s b^{-1})^2}{4},
 \qquad r,s\in\mathbb Z_{>0},
 \label{eq:kac-poles}
\end{equation}
corresponding to internal momenta $\alpha_{r,s}^{\pm}=\frac{Q\pm(rb+s b^{-1})}{2}$, with the reflection-related values 
representing the same weight. For fixed $b$, these locations do not move with the external displacement $\eps$. They therefore do 
not form an additional moving pair responsible for the selected $\eps^{-1}$ singularity. We assume generic external data so that 
neither selected pinch point coincides with a Kac pole. A global contour deformation must nevertheless keep track of these fixed 
block poles, as well as of the DOZZ poles; possible cancellations between block poles and zeros of the DOZZ factors are not 
needed for the local pinch argument and are not assumed here.

\begin{table}[!t]
\centering
\small
\renewcommand{\arraystretch}{1.18}
\begin{tabular}{@{}>{\raggedright\arraybackslash}p{0.23\textwidth} >{\raggedright\arraybackslash}p{0.30\textwidth} >{\raggedright\arraybackslash}p{0.41\textwidth}@{}}
\toprule
\textbf{Collision class} & \textbf{Required condition} &
\textbf{Contour geometry and contribution} \\
\midrule
Selected primary/shadow pinch
& $\alpha_{12}+\alpha_{34}=b$,\newline
  $\lambda_{mn}+\lambda_{m'n'}=b^{-1}$
& Opposite-side poles coalesce and trap the transported contour. This is the selected simple-pole contribution, proportional to $\eps^{-1}$. \\
\addlinespace
Other opposite-side cross-orbit pairings (difference type)
& $\alpha_{34}-\alpha_{12}=\pm(Q+\lambda_{mn}+\lambda_{m'n'})$
& An additional affine relation is required. Such collisions occur, if at all, only on lower-dimensional subloci and are absent at a generic point of the one-screening divisor. \\
\addlinespace
Other opposite-side cross-orbit pairings (sum type)
& $\alpha_{12}+\alpha_{34}=3Q+\lambda_{mn}+\lambda_{m'n'}$
& Incompatible with $\alpha_{12}+\alpha_{34}=b$ for $b>0$ and $\lambda_{mn},\lambda_{m'n'}\geq0$. No collision occurs on the one-screening divisor. \\
\addlinespace
Same-side cross-orbit coincidence
& $Q-\alpha_{12}-\lambda_{mn}=\alpha_{34}-Q-\lambda_{m'n'}$,\newline
  $\lambda_{mn}-\lambda_{m'n'}=2Q-b=b+2b^{-1}$ on the divisor
& Both poles remain on the same side of $\mathcal C_0$; their reflected images remain on the other side. The contour is not trapped, so no $\eps^{-1}$ term is generated. \\
\addlinespace
Pair-difference pole families
& Additional affine relation among the $s_i$
& Absent for generic external parameters. They do not produce an additional generic one-screening pinch. \\
\bottomrule
\end{tabular}
\caption{Classification of possible pole collisions at the one-screening divisor. Here $\lambda_{mn}=mb+n/b$, $m,n\in\mathbb Z_{\geq0}$, and $Q=b+b^{-1}$. The classification concerns the generic point of the divisor; additional collisions may occur on lower-dimensional subloci.}
\label{tab:one-screening-pole-collisions}
\end{table}

\subsection{Primary and shadow pinching pairs}
\label{subsec:primary-shadow-pairs}
The first relevant collision occurs at
\begin{equation}
 a_\sigma=b\sigma.
 \label{eq:a-sigma}
\end{equation}
One pole comes from the second DOZZ factor at
\begin{equation}
 p_R^{(\sigma)}=\alpha_{34}=b\sigma+\eps.
 \label{eq:pR-primary}
\end{equation}
The other comes from the dual-shifted reflected family of the first DOZZ factor:
\begin{equation}
 p_L^{(\sigma)}=Q-\alpha_{12}-b^{-1}
 =Q-b(1-\sigma)-b^{-1}=b\sigma.
 \label{eq:pL-primary}
\end{equation}
Thus
\begin{equation}
 p_R^{(\sigma)}-p_L^{(\sigma)}=\eps.
 \label{eq:gap-primary}
\end{equation}
At the starting point these are the left and right poles displayed in eq.~(\ref{eq:initial-primary-sides}). 
They approach one another from opposite sides of the transported contour and pinch it at $\eps=0$.

The second collision occurs at
\begin{equation}
 a_{1-\sigma}=b(1-\sigma).
 \label{eq:a-shadow}
\end{equation}
One pole comes from the unshifted sum family of the first DOZZ factor:
\begin{equation}
 p_R^{(1-\sigma)}=\alpha_{12}=b(1-\sigma).
 \label{eq:pR-shadow}
\end{equation}
The other comes from the dual-shifted reflected family of the second DOZZ factor:
\begin{equation}
 p_L^{(1-\sigma)}=Q-\alpha_{34}-b^{-1}
 =Q-b\sigma-\eps-b^{-1}
 =b(1-\sigma)-\eps.
 \label{eq:pL-shadow}
\end{equation}
Again,
\begin{equation}
 p_R^{(1-\sigma)}-p_L^{(1-\sigma)}=\eps.
 \label{eq:gap-shadow}
\end{equation}
At the starting point these are the right and left poles in eq.~(\ref{eq:initial-shadow-sides}). 
The two inequivalent pinching orbits are therefore represented by $b\sigma$ and $b(1-\sigma)$.

\begin{remark}[Reflection images and the two pinching orbits]
Each representative has a reflected image at $Q-a$. The four solutions of the two opposite-side collision equations are 
distributed as follows. In the first equation of (\ref{eq:opposite-side-collisions}), the allocation $(n,n')=(1,0)$ gives the 
primary representative $b\sigma$, whereas $(0,1)$ gives the reflected shadow representative $Q-b(1-\sigma)$. In the second 
equation, $(0,1)$ gives the shadow representative $b(1-\sigma)$, whereas $(1,0)$ gives the reflected primary representative $Q-
b\sigma$. Thus the four contour locations form two reflection orbits, represented by $b\sigma$ and $b(1-\sigma)$. The full-line 
representation counts each reflection pair twice, and its overall factor $1/2$ removes this duplication. The statement concerns 
the coefficient of the singularity at the divisor $\sum_i\alpha_i=b$. It does not assert that no other discrete terms occur 
elsewhere along a global continuation path.
\end{remark}

\subsection{A local pinch lemma}
\begin{lemma}[Local contour pinch]
\label{lem:pinch}
Let two simple poles $p_L$ and
$p_R=p_L+\eps$ approach a smooth contour from opposite
sides. Suppose that, in a suitable local coordinate, the
integrand takes the form
\begin{equation}
 f(\alpha,\eps)=
 \frac{A(\eps)}
 {(\alpha-p_L)(\alpha-p_R)}
 +f_{\mathrm{reg}}(\alpha,\eps),
\end{equation}
where $A(\eps)$ is holomorphic near $\eps=0$ and
$f_{\mathrm{reg}}$ remains uniformly bounded on the
local contour segment as $\eps\to0$.
Choose a transverse slice on which $\eps$ is positive
real, and orient the contour upwards. With the measure
$\dd\alpha/(2\pi\ii)$, the singular part of the local
integral is
\begin{equation}
 \int_{\mathcal C_{\mathrm{loc}}}
 \frac{\dd\alpha}{2\pi\ii}\,
 f(\alpha,\eps)
 =
 -\frac{A(0)}{\eps}+O(1).
 \label{eq:pinch-lemma-result}
\end{equation}
The coefficient of the singular term for complex
$\eps$ is obtained by meromorphic continuation from
this transverse slice.
\end{lemma}

\begin{proof}
Choose a local coordinate in which the contour is a
vertical segment through the midpoint of the two poles.
Writing
\begin{equation}
 \alpha=\frac{p_L+p_R}{2}+\ii y,
 \qquad
 \dd\alpha=\ii\dd y,
 \qquad -\delta\leq y\leq\delta,
\end{equation}
with fixed $\delta>0$, we obtain
\begin{equation}
 (\alpha-p_L)(\alpha-p_R)
 =-\left(y^2+\frac{\eps^2}{4}\right).
\end{equation}
Consequently, for $\eps>0$,
\begin{align}
 &\int_{\mathcal C_{\mathrm{loc}}}
 \frac{\dd\alpha}{2\pi\ii}\,
 \frac{A(\eps)}
 {(\alpha-p_L)(\alpha-p_R)}
 \nonumber\\
 &\qquad=
 -\frac{A(\eps)}{2\pi}
 \int_{-\delta}^{\delta}
 \frac{\dd y}{y^2+\eps^2/4}
 \nonumber\\
 &\qquad=
 -\frac{2A(\eps)}{\pi\eps}
 \arctan\frac{2\delta}{\eps}.
\end{align}
Since $\delta$ is fixed, the large-argument expansion
of the $\arctan$ gives
\begin{equation}
 \arctan\frac{2\delta}{\eps}
 =
 \frac{\pi}{2}
 -\frac{\eps}{2\delta}
 +\order{\eps^3}.
\end{equation}
It follows that
\begin{align}
 &\int_{\mathcal C_{\mathrm{loc}}}
 \frac{\dd\alpha}{2\pi\ii}\,
 \frac{A(\eps)}
 {(\alpha-p_L)(\alpha-p_R)}
 \nonumber\\
 &\qquad=
 -\frac{A(\eps)}{\eps}
 +\frac{A(\eps)}{\pi\delta}
 +\order{\eps^2}.
\end{align}
Since $A(\eps)$ is holomorphic near $\eps=0$,
$A(\eps)=A(0)+\order{\eps}$, and hence
\begin{equation}
 -\frac{A(\eps)}{\eps}
 =
 -\frac{A(0)}{\eps}+O(1).
\end{equation}
Thus the singular part of the local integral is
\begin{equation}
 -\frac{A(0)}{\eps}+O(1).
\end{equation}
The uniformly bounded regular part contributes $O(1)$
on the finite local segment. The remainder of the
contour, provided it stays away from other singularities,
also gives a bounded contribution. This proves the
lemma.
\end{proof}

\section{Exact DOZZ residues and the spectral pinch}
\label{sec:residues}

\subsection{The dual-screening residue of one DOZZ constant}
We first establish the exact three-point residue that will appear at both pinches. For $t_1+t_2+t_3=1$, 
let us define
\begin{equation}
 D_b(t_1,t_2,t_3)
 :=\lim_{\delta\to0}\delta\,C(bt_1,bt_2,bt_3+\delta),
 \label{eq:Db-definition}
\end{equation}
where $\delta$ is a shift of the third Liouville momentum, not of its rescaled variable.

\begin{proposition}[Exact one-dual-screening DOZZ residue]
\label{prop:exact-dozz-residue}
For generic $t_i$ with $t_1+t_2+t_3=1$,
\begin{equation}
 \boxed{
 D_b(t_1,t_2,t_3)
 =-\pi\widetilde\mu\prod_{i=1}^3
 \frac{\Gamma(1-2t_i)}{\Gamma(2t_i)}.
 }
 \label{eq:Db-exact}
\end{equation}
The result is exact at finite $b$.
\end{proposition}

\begin{proof}
Let us write the exact DOZZ constant in the light parametrization $\alpha_i=b\rho_i$ and put $S=\rho_1+\rho_2+\rho_3$. In the exact rearrangement used in \cite{OurDOZZ},
\begin{align}
 C(b\rho_1,b\rho_2,b\rho_3)
 &=\mathcal P_b(\boldsymbol\rho)\mathcal A_b(\boldsymbol\rho),\\
 \mathcal P_b
 &=\frac{\pi\widetilde\mu\gamma(b^{-2})}{b^5}
 \left[\pi\mu\gamma(b^2)b^{-2b^2}\right]^{1-S}
 \gamma(S-1-b^{-2}),\\
 \mathcal A_b
 &=b^2\frac{\Upsilon_b'(0)\prod_i\Upsilon_b(2b\rho_i)}
 {\Upsilon_b(b(S-1))\prod_i\Upsilon_b(br_i)},
 \label{eq:DOZZ-exact-split}
\end{align}
where $r_i=S-2\rho_i$. Let $S=1+\eta$ and take $\rho_3=t_3+\eta$ with $\rho_1=t_1$, $\rho_2=t_2$. Since $\Upsilon_b(b\eta)=b\eta\Upsilon_b'(0)+O(\eta^2)$, the pole of $\mathcal A_b$ is simple. At $\eta=0$,
\begin{equation}
 \gamma(b^{-2})\gamma(-b^{-2})=-b^4,
 \qquad \mathcal P_b\big|_{\eta=0}=-\frac{\pi\widetilde\mu}{b}.
\end{equation}
The residue with respect to $\eta$ is therefore
\begin{equation}
 \Res_{\eta=0}C(b\boldsymbol\rho)
 =-\pi\widetilde\mu\,
 \frac{\prod_i\Upsilon_b(2bt_i)}
 {\prod_i\Upsilon_b(b(1-2t_i))}.
 \label{eq:Db-Upsilon}
\end{equation}
The shift relation \eqref{eq:ups-dual-shift} and reflection identity \eqref{eq:ups-reflection} imply
\begin{align}
 \Upsilon_b(2bt_i)
 &=\Upsilon_b(Q-2bt_i)\nonumber\\
 &=\gamma(1-2t_i)b^{1-4t_i}
 \Upsilon_b\bigl(b(1-2t_i)\bigr).
 \label{eq:Upsilon-ratio-res}
\end{align}
Multiplying over $i$ and using $\sum_i t_i=1$ gives
\begin{equation}
 \frac{\prod_i\Upsilon_b(2bt_i)}
 {\prod_i\Upsilon_b(b(1-2t_i))}
 =b^{-1}\prod_i\gamma(1-2t_i).
\end{equation}
Finally, the shift $\delta$ in \eqref{eq:Db-definition} is $b\eta$, so the residue with respect to $\delta$ is $b$ times the residue with respect to $\eta$. Substituting \eqref{eq:Upsilon-ratio-res} into \eqref{eq:Db-Upsilon} yields
\begin{equation}
 D_b=-\pi\widetilde\mu\prod_i\gamma(1-2t_i),
\end{equation}
which is \eqref{eq:Db-exact}.
\end{proof}

For the two resonant triples we define
\begin{align}
 C_\Delta&:=\pi\frac{\Gamma(1-2s_1)\Gamma(1-2s_2)\Gamma(1-2\sigma)}
 {\Gamma(2s_1)\Gamma(2s_2)\Gamma(2\sigma)},
 \label{eq:Cdelta}\\
 C_{\widetilde\Delta}&:=\pi\frac{\Gamma(1-2s_3)\Gamma(1-2s_4)\Gamma(2\sigma-1)}
 {\Gamma(2s_3)\Gamma(2s_4)\Gamma(2-2\sigma)}.
 \label{eq:Cshadow}
\end{align}
Since $(s_1,s_2,\sigma)$ and $(1-\sigma,s_3,s_4)$ each sum to one, proposition \ref{prop:exact-dozz-residue} gives
\begin{equation}
 D_b(s_1,s_2,\sigma)=-\widetilde\mu C_\Delta,
 \qquad
 D_b(1-\sigma,s_3,s_4)=-\widetilde\mu C_{\widetilde\Delta}.
 \label{eq:Dtwo}
\end{equation}
These are exact identities, not small-$b$ expansions.

\subsection{Ordinary DOZZ poles and reflection}
We need two elementary residues at the ordinary DOZZ poles.
In the normalization of equation (\ref{eq:reflection-convention}),
\begin{equation}
 \Res_{\alpha=a_1+a_2}C(a_1,a_2,\alpha)
 =-R_b(a_1+a_2),
 \label{eq:ordinary-difference-res}
\end{equation}
whereas
\begin{equation}
 \Res_{\alpha=a_1+a_2}C(Q-\alpha,a_1,a_2)
 =-1.
 \label{eq:ordinary-Q-res}
\end{equation}

To establish the second identity, set $\beta=Q-\alpha$.
At $\beta=\beta_0:=Q-a_1-a_2$, the sum of the three
arguments of $C(\beta,a_1,a_2)$ equals $Q$. The three
nonvanishing denominator factors in the DOZZ formula
then become
\begin{equation}
 \Upsilon_b(Q-2a_2),\qquad
 \Upsilon_b(Q-2a_1),\qquad
 \Upsilon_b(2a_1+2a_2-Q).
\end{equation}
By the reflection identity
$\Upsilon_b(Q-x)=\Upsilon_b(x)$, these factors are
respectively equal to
\begin{equation}
 \Upsilon_b(2a_2),\qquad
 \Upsilon_b(2a_1),\qquad
 \Upsilon_b(2Q-2a_1-2a_2),
\end{equation}
and therefore cancel the corresponding numerator
factors. The remaining denominator factor has a simple
zero,
\begin{equation}
 \Upsilon_b(\beta+a_1+a_2-Q)
 =
 \Upsilon_b'(0)(\beta-\beta_0)
 +O((\beta-\beta_0)^2).
\end{equation}
The factor $\Upsilon_b'(0)$ cancels against the
corresponding numerator factor, while the DOZZ
normalization prefactor equals unity at $\beta=\beta_0$.
Consequently,
\begin{equation}
 C(\beta,a_1,a_2)
 =
 \frac{1}{\beta-\beta_0}+O(1).
\end{equation}
Since
\[
 \beta-\beta_0
 =a_1+a_2-\alpha,
\]
the residue with respect to $\alpha$ is $-1$, which
establishes (\ref{eq:ordinary-Q-res}).

The first identity follows from the reflection relation.
Indeed, using the permutation symmetry of the DOZZ
constant, we have
\begin{equation}
 C(a_1,a_2,\alpha)
 =
 R_b(\alpha)C(a_1,a_2,Q-\alpha).
\end{equation}
As $\alpha\to a_1+a_2$, the second structure constant
has residue $-1$ with respect to $\alpha$. Multiplication
by the regular reflection amplitude therefore gives equation
(\ref{eq:ordinary-difference-res}).

For the reflected second vertex we will also use
\begin{equation}
 C(Q-\alpha,a_1,a_2)
 =
 R_b(\alpha)^{-1}C(\alpha,a_1,a_2).
 \label{eq:reflected-second}
\end{equation}

\subsection{Residues of the two pinching pairs}
\label{subsec:two-pinch-residues}
We now evaluate the residues of the two DOZZ factors at the two members
of each pinching pair. It is important to keep the two pole positions
distinct until the limit $\eps\to0$ is taken.

At the primary pinch, the poles are
\begin{equation}
 p_L^{(\sigma)}=b\sigma,
 \qquad
 p_R^{(\sigma)}=\alpha_{34}=b\sigma+\eps.
 \label{eq:primary-poles-residue-audit}
\end{equation}
The first DOZZ factor has its dual-screening pole at the fixed point
$p_L^{(\sigma)}$. By proposition \ref{prop:exact-dozz-residue},
\begin{equation}
 \Res_{\alpha=p_L^{(\sigma)}}
 C(\alpha_1,\alpha_2,\alpha)
 =D_b(s_1,s_2,\sigma)
 =-\widetilde\mu C_\Delta.
 \label{eq:primary-first-res}
\end{equation}
At $\alpha=p_R^{(\sigma)}$, the sum of the three arguments of the
second DOZZ coefficient is $Q$. Its ordinary sum-$Q$ pole therefore has
residue
\begin{equation}
 \Res_{\alpha=p_R^{(\sigma)}}
 C(Q-\alpha,\alpha_3,\alpha_4)=-1.
 \label{eq:primary-second-res-audit}
\end{equation}
Thus, the coefficient $A_\sigma$ multiplying the two
pole factors in the local pinch integrand is
\begin{equation}
 A_\sigma=
 \Res_{\alpha=p_L^{(\sigma)}}
 C(\alpha_1,\alpha_2,\alpha)\,
 \Res_{\alpha=p_R^{(\sigma)}}
 C(Q-\alpha,\alpha_3,\alpha_4)
 =-D_b(s_1,s_2,\sigma).
\end{equation}

For the shadow pinch, the two poles are instead
\begin{equation}
 p_R^{(1-\sigma)}=\alpha_{12}=b(1-\sigma),
 \qquad
 p_L^{(1-\sigma)}=Q-\alpha_{34}-b^{-1}
 =b(1-\sigma)-\eps.
 \label{eq:shadow-poles-residue-audit}
\end{equation}
The first DOZZ factor has an ordinary difference pole at $p_R^{(1-\sigma)}$:
\begin{equation}
 \Res_{\alpha=p_R^{(1-\sigma)}}
 C(\alpha_1,\alpha_2,\alpha)
 =-R_b\!\left(p_R^{(1-\sigma)}\right).
 \label{eq:shadow-first-res}
\end{equation}
The second DOZZ factor has its dual-screening pole at
$p_L^{(1-\sigma)}$, not at $p_R^{(1-\sigma)}$ when $\eps\ne0$.
The residue formula of proposition \ref{prop:exact-dozz-residue} applies here by
permutation symmetry of the DOZZ constant: the first Liouville
momentum is the varying argument, while the other two are held fixed.
Using the reflection relation
\begin{equation}
 C(Q-\alpha,\alpha_3,\alpha_4)
 =R_b(\alpha)^{-1}C(\alpha,\alpha_3,\alpha_4),
 \label{eq:shadow-reflection-audit}
\end{equation}
we obtain
\begin{align}
 &\Res_{\alpha=p_L^{(1-\sigma)}}
 C(Q-\alpha,\alpha_3,\alpha_4)
 \nonumber\\
 &\quad=
 R_b\!\left(p_L^{(1-\sigma)}\right)^{-1}
 D_b\!\left(1-\sigma-\frac{\eps}{b},
                 s_3,s_4+\frac{\eps}{b}\right).
 \label{eq:shadow-second-res}
\end{align}
The three rescaled arguments in this $D_b$ sum to one
for every $\eps$, as required by the exact dual-screening
residue. Multiplying the two local residues gives
\begin{align}
 A_{1-\sigma}(\eps)
 &=
 -\frac{R_b(p_R^{(1-\sigma)})}
 {R_b(p_L^{(1-\sigma)})}
 D_b\!\left(
 1-\sigma-\frac{\eps}{b},
 s_3,s_4+\frac{\eps}{b}
 \right).
\end{align}
Since both pole positions approach $b(1-\sigma)$,
the reflection-amplitude ratio tends to one.
Consequently,
\begin{equation}
 A_{1-\sigma}(\eps)
 =
 -D_b(1-\sigma,s_3,s_4)+O(\eps).
 \label{eq:shadow-local-product-audit}
\end{equation}

Thus both pinching pairs have the same local numerator
structure, $-D_b$, with the appropriate resonant triple.
The local pinch lemma \ref{lem:pinch} therefore gives
\begin{equation}
 \frac{D_b(s_1,s_2,\sigma)}{\eps},
 \qquad
 \frac{D_b(1-\sigma,s_3,s_4)}{\eps}
\end{equation}
for the primary and shadow representatives, respectively,
up to terms that remain bounded as $\eps\to0$.
The reflection reduction of the full-line spectral
integral, together with its overall factor $1/2$, is
accounted for in the normalization of the theorem below.
The resulting singular coefficient is stated in theorem \ref{thm:main};
it does not determine the regular remainder of the
analytically continued correlator.

\subsection{The singular part of the spectral integral}
\begin{theorem}[Two-family residue of the continued Liouville four-point function]
\label{thm:main}
Assume $b>0$, $b^2\notin\mathbb Q$, and generic external
parameters satisfying equation (\ref{eq:epsilon-path}) in a neighbourhood
of $\eps=0$. Suppose that the transported, reflection-symmetric
$s$-channel contour separates the two selected opposite-side
DOZZ pole pairs identified in section \ref{sec:poles}, that neither
selected pinch point coincides with a Kac pole of the Virasoro
block, and that no additional opposite-side pinch occurs at
$\eps=0$. Coincidences of DOZZ poles that remain on the same
side of the transported contour are allowed. The singular
coefficient is first computed on the transverse slice
$\eps>0$ and then extended meromorphically in $\eps$.
Then the singular part of the continued four-point function is
\begin{align}
 G_b^{\mathrm{cont}}(\eps;x,\bar x)
 ={}&-\frac{\widetilde\mu}{\eps}\Big[
 C_\Delta\,
 \Fcal_{\sigma}^{(b)}(x)
 \Fcal_{\sigma}^{(b)}(\bar x)
 \nonumber\\[-2pt]
 &\hspace{24mm}+
 C_{\widetilde\Delta}\,
 \Fcal_{1-\sigma}^{(b)}(x)
 \Fcal_{1-\sigma}^{(b)}(\bar x)
 \Big]+O(1),
 \label{eq:main-spectral-residue}
\end{align}
where the blocks are evaluated at the resonant external
momenta $\alpha_i=bs_i$ and have internal momenta
$b\sigma$ and $b(1-\sigma)$, respectively. Equivalently,
\begin{align}
 \lim_{\eps\to0}\eps G_b^{\mathrm{cont}}(\eps;x,\bar x)
 =-\widetilde\mu\Big[
 &C_\Delta\,
 \Fcal_{\sigma}^{(b)}(x)
 \Fcal_{\sigma}^{(b)}(\bar x)
 \nonumber\\
 &+
 C_{\widetilde\Delta}\,
 \Fcal_{1-\sigma}^{(b)}(x)
 \Fcal_{1-\sigma}^{(b)}(\bar x)
 \Big].
 \label{eq:main-res-limit}
\end{align}
\end{theorem}

\begin{proof}
We first consider the primary pinch. Its two poles are
$p_L^{(\sigma)}=b\sigma$ and
$p_R^{(\sigma)}=b\sigma+\eps$, so their separation is
$\eps$ by eq.~(\ref{eq:gap-primary}). By equations
(\ref{eq:primary-first-res}) and (\ref{eq:ordinary-Q-res}), the product
of the two local DOZZ residues, which is the coefficient
multiplying the two pole factors, is
\begin{equation}
 P_\sigma
 =-D_b(s_1,s_2,\sigma).
\end{equation}

The remaining factor in the local integrand, including the
Virasoro block product, is holomorphic in the internal
and external momenta near the pinch. This follows from
the assumption that the pinch point does not coincide
with a Kac pole of the block. To see why it can be
evaluated at the resonant momenta when extracting the
singular coefficient, let
\[
 m_\sigma(\eps)
 =\frac{p_L^{(\sigma)}+p_R^{(\sigma)}}{2}
 =b\sigma+\frac{\eps}{2}.
\]
In the local coordinate $\alpha=m_\sigma(\eps)+\ii y$,
the block product has a Taylor expansion of the form
\begin{equation}
 \begin{aligned}
 &\Fcal_{\alpha}^{(b)}(x)
  \Fcal_{\alpha}^{(b)}(\bar x)\\
 &\quad=
 \Fcal_{\sigma}^{(b)}(x)
 \Fcal_{\sigma}^{(b)}(\bar x)
 +c_\sigma\ii y
 +O(y^2+\eps),
 \end{aligned}
\end{equation}
where $c_\sigma$ is finite. The term linear in $y$ is odd
on the symmetric local contour segment and does not
contribute to the singular part. The remaining corrections
give bounded contributions as $\eps\to0$. Thus the block
product can be replaced by its resonant value when
extracting the coefficient of $\eps^{-1}$.

The lemma \ref{lem:pinch} therefore gives
\[
 \frac{D_b(s_1,s_2,\sigma)}{\eps}
\]
times the resonant primary block product. Using
eq.~(\ref{eq:Dtwo}) gives the first term in
eq.~(\ref{eq:main-spectral-residue}).

In the full-line representation (\ref{eq:alpha-contour}),
the reflected image at $Q-b\sigma$ gives an identical
contribution. It is precisely compensated by the overall
factor $1/2$. Thus the primary reflection orbit contributes
the single term written above, with no residual factor of two.

We next consider the shadow pinch. By
eq.~(\ref{eq:shadow-local-product-audit}), the product of its
two local DOZZ residues is
\begin{equation}
 P_{1-\sigma}(\eps)
 =-D_b(1-\sigma,s_3,s_4)+O(\eps).
\end{equation}
The pole separation is again $\eps$. Since the selected
shadow pinch point does not coincide with a Kac pole,
the shadow block product is holomorphic in its internal
and external momenta near the pinch. The same local Taylor
expansion argument therefore allows us to evaluate it at
the resonant internal momentum $b(1-\sigma)$ and the
resonant external momenta $\alpha_i=bs_i$ when extracting
the coefficient of $\eps^{-1}$.

A second application of the local pinch lemma \ref{lem:pinch} gives
\[
 \frac{D_b(1-\sigma,s_3,s_4)}{\eps}
\]
times the resonant shadow block product. Using
eq.~(\ref{eq:Dtwo}) yields the second term in
eq.~(\ref{eq:main-spectral-residue}).

The reflected image at $Q-b(1-\sigma)$ gives the same
contribution and is removed by the same full-line factor
$1/2$.

Finally, the fixed Kac poles of the Virasoro block do not
move with $\eps$ and, by the genericity assumption in the
theorem, do not coincide with either selected pinch point.
They therefore do not contribute to the selected
$\eps^{-1}$ coefficient. The remaining DOZZ pole
coincidences are either same-side coincidences, which do
not trap the transported contour, or require additional
relations among the external parameters. By the
assumptions of the theorem, they likewise do not
contribute to the coefficient of $\eps^{-1}$.

Consequently, the singular coefficient is precisely the
sum of the primary and shadow contributions stated in
eq.~(\ref{eq:main-spectral-residue}). This proves the theorem.
\end{proof}

\begin{remark}[Scope of the spectral statement]
Theorem~\ref{thm:main} determines the coefficient of the
simple pole at the one-screening divisor. It does not
replace the full spectral representation by two discrete
blocks. The analytically continued correlator also contains
the deformed continuous contour and, depending on the
continuation path, other discrete terms. The continuation
must in addition be performed in the presence of the fixed
Kac poles of the Virasoro block. These contributions do
not change the coefficient of the simple pole, provided
neither selected pinch collides with a Kac pole and no
additional opposite-side pinch occurs at this divisor.
The statement is local in the external-momentum space
and is not a claim about the full spectrum at generic
light momenta.
\end{remark}

\section{The one-screening Coulomb-gas residue}
\label{sec:screening}
\subsection{Zero-mode residue}
The singular coefficient obtained from the spectral
representation also admits a direct Coulomb-gas
representation. In the free-field description, the
Liouville zero-mode imposes the neutrality condition:
the sum of the external Liouville momenta, together with
the charges of the screening insertions, must equal $Q$.
On the one-screening divisor,
\begin{equation}
 \sum_{i=1}^4\alpha_i
 =Q-\frac1b=b,
\end{equation}
so the four external operators supply a total charge
$Q-1/b$. A single insertion of the dual screening
operator $V_{1/b}$ supplies precisely the missing
charge $1/b$.

By Liouville self-duality, the corresponding screening
coupling is the dual cosmological constant
$\widetilde\mu$, related to $\mu$ by eq.~(\ref{eq:dual-mu}). 
Expanding the dual
screening interaction to first order, the term with one
integrated screening insertion gives the residue.
This use of the dual interaction is a representation
of the analytically continued residue; it does not
introduce a second, independent exponential interaction
into the standard Liouville action.

The free-field contractions between the four external operators give the factor
\(
\prod_{i<j}|z_{ij}|^{-4b^2s_is_j},
\)
while the contractions of the screening operator with the external operators give
\(
\prod_i|z_i-w|^{-4s_i}.
\)
We therefore introduce the one-screening Coulomb-gas integral
\begin{align}
\mathcal I_{\mathrm{scr}}(z_i,\bar z_i)
:={}&
\prod_{i<j}|z_{ij}|^{-4b^2s_is_j}
\int_{\mathbb C}\dd^2w
\prod_{i=1}^4|z_i-w|^{-4s_i}.
\label{eq:one-screen-integral}
\end{align}
Here $\dd^2w=\dd(\operatorname{Re}w)
\dd(\operatorname{Im}w)$ is the standard flat measure.
The contribution from the term linear in the dual screening interaction carries the coefficient $-\widetilde\mu$. The minus sign 
follows from the expansion of the screening interaction.
The integral in (\ref{eq:one-screen-integral}) is precisely the one-screening Liouville 
integral studied by Stieberger, Taylor and 
Zhu in equation~(10) of \cite{STZ}.\footnote{The present four-point integral 
corresponds to the $N=4$ case in their notation, with 
$\sigma_i=s_i$.}

The conformal weight of the dual screening operator is
\begin{equation}
 h_{1/b}=\frac1b\left(Q-\frac1b\right)=1.
 \label{eq:screen-weight}
\end{equation}
We denote its holomorphic part by
$S(w)$, so that
$V_{1/b}(w,\bar w)=S(w)\bar S(\bar w)$.
Thus $S(w)$ is a chiral primary field of conformal
weight one. Its operator product expansion with the
stress tensor is
\begin{equation}
 T(z)S(w)\sim
 \frac{S(w)}{(z-w)^2}
 +\frac{\partial_wS(w)}{z-w}.
\end{equation}
In terms of the Virasoro generators, this gives
\begin{equation}
 [L_n,S(w)]
 =\partial_w\bigl(w^{n+1}S(w)\bigr).
 \label{eq:screening-commutator}
\end{equation}

The chiral screening correlator is generally multivalued
in $w$. We therefore integrate $S(w)$ over a cycle
$\Gamma$ in the corresponding local system of branches
and define the screening charge
\begin{equation}
 \mathcal Q_\Gamma
 :=\int_\Gamma S(w)\dd w.
 \label{eq:screening-operator}
\end{equation}
Using eq.~(\ref{eq:screening-commutator}), its commutator
with a Virasoro generator becomes
\begin{equation}
 [L_n,\mathcal Q_\Gamma]
 =\int_\Gamma
 \partial_w\bigl(w^{n+1}S(w)\bigr)\dd w
 =0.
\end{equation}
For a closed cycle in the corresponding local system,
the integral of the total derivative vanishes. The same
holds for a relative cycle provided its boundary
contributions vanish. Hence the integrated screening
charge intertwines Virasoro representations.

\subsection{Conformal frame and holomorphic periods}
Let us choose
\begin{equation}
 (z_1,z_2,z_3,z_4)=(\infty,1,x,0),
 \qquad 0<x<1,
 \label{eq:canonical-frame}
\end{equation}
and initially take the convergence domain (\ref{eq:convergence-domain}). 
After extracting the standard factor associated with the insertion at infinity, 
the holomorphic screening differential is
\begin{equation}
 \omega(w;x)=w^{-2s_4}(w-x)^{-2s_3}(w-1)^{-2s_2}\dd w.
 \label{eq:screen-differential}
\end{equation}
There are two independent periods adapted to the $x\to0$ 
OPE channel:
\begin{align}
 I_\sigma(x)&:=\int_1^\infty
 w^{-2s_4}(w-x)^{-2s_3}(w-1)^{-2s_2}\dd w,
 \label{eq:Iprimary-def}\\
 I_{1-\sigma}(x)&:=\int_0^x
 w^{-2s_4}(x-w)^{-2s_3}(1-w)^{-2s_2}\dd w.
 \label{eq:Ishadow-def}
\end{align}
The branches are chosen by continuation from $0<x<1$
and the initial convergence domain.\footnote{
On the interval $0<w<x<1$, both $w-x$ and
$w-1$ are negative. Taking their boundary values from
the upper half-plane gives
\[
 (w-x)^{-2s_3}(w-1)^{-2s_2}
 =
 {\rm e}^{-2\pi\ii(s_2+s_3)}
 (x-w)^{-2s_3}(1-w)^{-2s_2}.
\]
We absorb the inverse of this constant phase into the
normalization of the corresponding twisted cycle.
Thus the real-interval representative of the shadow
period is written with positive factors
$(x-w)^{-2s_3}$ and $(1-w)^{-2s_2}$, as in
eq.~(\ref{eq:Ishadow-def}). All subsequent period
normalizations refer to this convention.}
The corresponding expressions for general complex $x$
follow by analytic continuation along specified paths
in the punctured sphere.

For the first period, set $t=1/w$. Since $s_1+s_2+s_3+s_4=1$,
\begin{align}
 I_\sigma(x)
 &=\int_0^1t^{-2s_1}(1-t)^{-2s_2}(1-xt)^{-2s_3}\dd t
 \nonumber\\
 &=B(1-2s_1,1-2s_2)
 {}_2F_1(2s_3,1-2s_1;2-2s_1-2s_2;x)
 \nonumber\\
 &=B(1-2s_1,1-2s_2)
 {}_2F_1(2s_3,1-2s_1;2\sigma;x).
 \label{eq:Iprimary-hypergeom}
\end{align}
For the second period, set $w=xt$:
\begin{align}
 I_{1-\sigma}(x)
 &=x^{1-2s_3-2s_4}
 \int_0^1t^{-2s_4}(1-t)^{-2s_3}(1-xt)^{-2s_2}\dd t
 \nonumber\\
 &=B(1-2s_4,1-2s_3)
 x^{1-2\sigma}
 {}_2F_1(2s_2,1-2s_4;2-2s_3-2s_4;x)
 \nonumber\\
 &=B(1-2s_4,1-2s_3)
 x^{1-2\sigma}
 {}_2F_1(2s_2,1-2s_4;2-2\sigma;x).
 \label{eq:Ishadow-hypergeom}
\end{align}
These are the two independent chiral periods of the one-screening integral. 
Dividing each period by its beta-function prefactor gives a solution with unit leading OPE coefficient.

\paragraph{Restoring the kinematic prefactor.}
In the conformal frame (\ref{eq:canonical-frame}), the external-external contractions in 
eq.~(\ref{eq:one-screen-integral}) give
\begin{equation}
 \Kcal_b(x,\bar x)
 =\abs{x}^{-4b^2s_3s_4}\abs{1-x}^{-4b^2s_2s_3}.
 \label{eq:kinematic-prefactor}
\end{equation}
The normalized holomorphic blocks are therefore
\begin{align}
 \Fcal_\sigma^{(b)}(x)
 &=x^{-2b^2s_3s_4}(1-x)^{-2b^2s_2s_3}
 {}_2F_1(2s_3,1-2s_1;2\sigma;x),
 \label{eq:block-primary}\\
 \Fcal_{1-\sigma}^{(b)}(x)
 &=x^{1-2\sigma-2b^2s_3s_4}(1-x)^{-2b^2s_2s_3}
 {}_2F_1(2s_2,1-2s_4;2-2\sigma;x).
 \label{eq:block-shadow}
\end{align}
The corresponding antiholomorphic blocks are obtained
by replacing $x$ with $\bar x$ while keeping the same
parameters $s_i$. Thus the products entering the residue
are $\Fcal(x)\Fcal(\bar x)$, rather than expressions in
which the Mellin weights are independently
complex-conjugated.

\section{\texorpdfstring{The periods are exact finite-$b$ Virasoro blocks}
{The periods are exact finite-b Virasoro blocks}}
\label{sec:blocks}

\subsection{Identification of the periods with Virasoro blocks}
\label{subsec:periods-virasoro}
The external weights are given by eq.~(\ref{eq:external-weights}).
We first determine the intermediate weights from the behaviour
of the two periods near $x=0$. Since the hypergeometric
functions in equations (\ref{eq:block-primary}) and (\ref{eq:block-shadow}) are
equal to one at $x=0$, the leading behaviour of the primary
period is
\begin{equation}
 \mathcal F_\sigma^{(b)}(x)
 \sim x^{-2b^2s_3s_4}.
\end{equation}
Comparing this with the standard $s$-channel OPE behaviour
$x^{h_\sigma-h_3-h_4}$ gives
\begin{equation}
 h_\sigma-h_3-h_4=-2b^2s_3s_4.
\end{equation}
Using $h_i=s_i+b^2s_i(1-s_i)$ and
$\sigma=s_3+s_4$, we find
\begin{equation}
 h_\sigma
 =\sigma+b^2\sigma(1-\sigma)
 =h_{b\sigma}.
\end{equation}

Similarly, the shadow period behaves as
\begin{equation}
 \mathcal F_{1-\sigma}^{(b)}(x)
 \sim x^{1-2\sigma-2b^2s_3s_4}.
\end{equation}
Its OPE exponent therefore gives
\begin{equation}
 h_{1-\sigma}-h_3-h_4
 =1-2\sigma-2b^2s_3s_4,
\end{equation}
and hence\footnote{The two intermediate momenta admit a direct interpretation in the Coulomb-gas representation. They arise from 
the different ways in which the screening insertion contributes to the local operator product expansion in the $x\to0$ channel. 
Recall that the two periods are represented by integration over the intervals $1<w<\infty$ and $0<w<x$, respectively. For the 
period $I_\sigma$, the screening point remains outside the region in which the two external insertion points $z_3=x$ and $z_4=0$ 
coalesce. In particular, as $x\to0$, the screening coordinate does not scale with $x$ and remains separated from the two external 
insertions. The local operator product expansion therefore involves only the two external operators, and the corresponding 
intermediate Liouville momentum is
\[
\alpha_{\mathrm{int}}=\alpha_3+\alpha_4=b(s_3+s_4)=b\sigma.
\]
For the period $I_{1-\sigma}$, the situation is different. Its integration interval lies entirely in the region between the two 
coalescing external insertions. Upon setting $w=xt$, the screening coordinate scales with $x$ and approaches the same OPE region 
as the two external operators. The screening insertion therefore contributes its charge $1/b$ to the intermediate momentum, which 
becomes
\[
\alpha_{\mathrm{int}}
=\alpha_3+\alpha_4+\frac1b
=b\sigma+\frac1b
=Q-b(1-\sigma).
\]
The last expression is related by Liouville reflection, $\alpha\mapsto Q-\alpha$, to the momentum $b(1-\sigma)$. Since reflected 
Liouville momenta have identical conformal weights, the corresponding intermediate weight is $h_{b(1-\sigma)}$. Thus, the two 
intermediate families originate from whether or not the screening charge participates in the local OPE of the external pair at 
$z_3=x$ and $z_4=0$.}
\begin{equation}
 h_{1-\sigma}
 =1-\sigma+b^2\sigma(1-\sigma)
 =h_{b(1-\sigma)}.
\end{equation}

These OPE behaviours determine the intermediate weights, but do not yet establish the identification with the full Virasoro 
blocks. To make this identification, we use the fact that the screening current has conformal weight one and that its integrated 
insertion commutes with the Virasoro generators.

Consider the chiral free-field correlator with one screening insertion,
\begin{equation}
\left\langle
\prod_{i=1}^4 V_{\alpha_i}(z_i)S(w)
\right\rangle_0,
\end{equation}
where the subscript $0$ denotes the free-field correlator. The Ward identity for the stress tensor contains, in addition to the contributions from the four external primaries, a contribution from the screening current. Using its OPE with the stress tensor, this contribution takes the form
\begin{equation}
\left(
\frac{1}{(z-w)^2}
+\frac{1}{z-w}\partial_w
\right)
\left\langle
\prod_{i=1}^4 V_{\alpha_i}(z_i)S(w)
\right\rangle_0.
\end{equation}
The crucial observation is that this expression is a total derivative:
\begin{equation}
\left(
\frac{1}{(z-w)^2}
+\frac{1}{z-w}\partial_w
\right)
\left\langle
\prod_{i=1}^4 V_{\alpha_i}(z_i)S(w)
\right\rangle_0
=
\partial_w\left[
\frac{1}{z-w}
\left\langle
\prod_{i=1}^4 V_{\alpha_i}(z_i)S(w)
\right\rangle_0
\right].
\end{equation}
Consequently, its integral over a closed cycle in the corresponding local system of branches vanishes. The same holds for an admissible relative cycle provided its boundary contribution vanishes. After integration over the screening coordinate, the Ward identity therefore reduces to
\[
\begin{aligned}
\left\langle
T(z)\prod_{i=1}^4 V_{\alpha_i}(z_i)
\,\mathcal Q_\Gamma
\right\rangle_0
={}&
\sum_{i=1}^4
\left(
\frac{h_i}{(z-z_i)^2}
+\frac{1}{z-z_i}\partial_{z_i}
\right)
\\
&\times
\left\langle
\prod_{i=1}^4 V_{\alpha_i}(z_i)
\,\mathcal Q_\Gamma
\right\rangle_0 .
\end{aligned}
\]
Thus the integrated screening insertion does not produce an additional term in the Virasoro Ward identity. The resulting chiral 
matrix element transforms as a four-point correlator of the external primaries with weights $h_i$. This is the Ward-identity 
consequence of the commutation relation (\ref{eq:screening-commutator}).

The choice of screening cycle determines the intermediate channel. In particular, the two independent twisted cycles give the two 
periods considered above. The real-interval integrals in eqs.~(\ref{eq:Iprimary-def})
and (\ref{eq:Ishadow-def}) are the Euler representations of 
these cycle integrals. They are obtained by deforming Pochhammer contours, with the corresponding monodromy factors included in 
the normalization.\footnote{Cf.~appendix~\ref{app:periods}.} 
Thus the screening argument applies to the periods, although the open intervals themselves are not closed screening contours.

The Ward identities establish Virasoro covariance, while the choice of cycle and the corresponding OPE behaviour identify the 
intermediate representation. Finally, the beta-function normalization gives unit coefficient for the leading OPE term of each 
period. Since a Virasoro conformal block in a generic Verma module is uniquely fixed by its external and intermediate weights and 
this leading coefficient, the two periods are the corresponding conformal blocks to all descendant levels.

\begin{proposition}[Exact finite-$b$ block representation]
\label{prop:exact-blocks}
For generic $s_i$ satisfying $\sum_i s_i=1$, the functions
in equations
(\ref{eq:block-primary}) and (\ref{eq:block-shadow}) are normalized
Virasoro conformal blocks with central charge
\begin{equation}
 \cL=1+6Q^2,
\end{equation}
external weights
\begin{equation}
 h_i=s_i+b^2s_i(1-s_i),
\end{equation}
and intermediate weights $h_{b\sigma}$ and
$h_{b(1-\sigma)}$, respectively. The result is exact for
finite $b$ and extends meromorphically in the $s_i$.\footnote{
These blocks may be viewed as exact finite-$b$
quantum deformations of global conformal blocks. Their
hypergeometric structure is already present at finite
$b$, while the quantum deformation is encoded in the
universal kinematic prefactor. In the limit $b\to0$,
they reduce to the corresponding global conformal blocks.}
\end{proposition}

\begin{proof}
The integrated screening construction ensures that both periods satisfy the Virasoro Ward identities. Their respective OPE 
behaviours determine the intermediate weights, while their beta-function normalizations fix the leading coefficients to one. They 
therefore coincide with the uniquely normalized Virasoro blocks for generic Verma modules. The identification then extends by 
meromorphic continuation.
\end{proof}

\subsection{Low-level checks from the Gram matrix}
Although the screening-current argument establishes the
all-level identification, it is useful to verify the
normalization directly at low levels. For a generic
internal weight $h$, the level-one coefficient of the
standard $s$-channel Virasoro block is
\begin{equation}
 a_1=
 \frac{(h+h_2-h_1)(h+h_3-h_4)}{2h}.
 \label{eq:level-one-general}
\end{equation}
For the primary family this becomes
\begin{equation}
 a_1^{(\sigma)}
 =\frac{s_3(1-2s_1)}{\sigma}
 +2b^2s_2s_3,
 \label{eq:level-one-primary}
\end{equation}
which agrees with the coefficient of $x$ in the expansion 
of~(\ref{eq:block-primary}). For the shadow family,
\begin{equation}
 a_1^{(1-\sigma)}
 =\frac{s_2(1-2s_4)}{1-\sigma}
 +2b^2s_2s_3,
 \label{eq:level-one-shadow}
\end{equation}
which agrees with the expansion of
(\ref{eq:block-shadow}) after its leading OPE power
is factored out.

At level two, use the basis
$\{L_{-2}|h\rangle,L_{-1}^2|h\rangle\}$.
The Gram matrix is
\begin{equation}
 G^{(2)}(h)=
 \begin{pmatrix}
 \cL/2+4h&6h\\
 6h&4h(2h+1)
 \end{pmatrix}.
 \label{eq:gram-level2}
\end{equation}
The two three-point descendant vectors are
\begin{align}
 \mathbfit{\gamma}_{12}&=
 \begin{pmatrix}
 h+2h_2-h_1\\
 (h+h_2-h_1)(h+h_2-h_1+1)
 \end{pmatrix},\\
 \mathbfit{\gamma}_{34}&=
 \begin{pmatrix}
 h+2h_3-h_4\\
 (h+h_3-h_4)(h+h_3-h_4+1)
 \end{pmatrix}.
 \label{eq:gamma-vectors}
\end{align}
The level-two block coefficient is
\begin{equation}
 a_2=
 \mathbfit{\gamma}_{12}^{\mathsf T}
 \bigl(G^{(2)}(h)\bigr)^{-1}
 \mathbfit{\gamma}_{34}.
 \label{eq:a2-gram}
\end{equation}

For the primary block, define
\begin{equation}
 A=2s_3,\qquad
 B=1-2s_1,\qquad
 C=2\sigma,\qquad
 \kappa=2b^2s_2s_3.
 \label{eq:ABC-primary}
\end{equation}
After removing its leading OPE power, the expansion
of~(\ref{eq:block-primary}) is
\begin{equation}
 1+a_1^{(\sigma)}x+a_2^{(\sigma)}x^2+\cdots,
\end{equation}
where
\begin{equation}
\begin{aligned}
 a_2^{(\sigma)}
 ={}&
 \frac{A(A+1)B(B+1)}{2C(C+1)}
 +\kappa\frac{AB}{C}
 +\frac{\kappa(\kappa+1)}{2}
 \\[3pt]
 ={}&
 \frac{s_3(2s_3+1)(1-2s_1)(1-s_1)}
 {\sigma(2\sigma+1)}
 +\frac{2b^2s_2s_3^2(1-2s_1)}{\sigma}
 \\[3pt]
 &\quad
 +b^2s_2s_3(1+2b^2s_2s_3).
\end{aligned}
\label{eq:a2-primary-hyper}
\end{equation}
Substituting
$h_i=s_i+b^2s_i(1-s_i)$ and $h=h_\sigma$
into eq.~(\ref{eq:a2-gram}), and using
$s_1+s_2+s_3+s_4=1$, gives exactly
eq.~(\ref{eq:a2-primary-hyper}).

For the shadow block, define
\begin{equation}
 A'=2s_2,\qquad
 B'=1-2s_4,\qquad
 C'=2(1-\sigma),\qquad
 \kappa=2b^2s_2s_3.
\end{equation}
Its level-two coefficient is
\begin{equation}
\begin{aligned}
 a_2^{(1-\sigma)}
 ={}&
 \frac{A'(A'+1)B'(B'+1)}{2C'(C'+1)}
 +\kappa\frac{A'B'}{C'}
 +\frac{\kappa(\kappa+1)}{2}
 \\[3pt]
 ={}&
 \frac{s_2(2s_2+1)(1-2s_4)(1-s_4)}
 {(1-\sigma)(3-2\sigma)}
 +\frac{2b^2s_2^2s_3(1-2s_4)}{1-\sigma}
 \\[3pt]
 &\quad
 +b^2s_2s_3(1+2b^2s_2s_3).
\end{aligned}
\label{eq:a2-shadow-hyper}
\end{equation}
Substituting $h=h_{1-\sigma}$ and the external weights
into eq.~(\ref{eq:a2-gram}), again using
$\sum_i s_i=1$, reproduces
eq.~(\ref{eq:a2-shadow-hyper}).

These level-one and level-two calculations provide
independent algebraic checks of the exact block
identification. The all-level statement, however,
follows from the screening intertwiner and not from
extrapolation of the low-level checks.

\section{Monodromy-invariant pairing of the two periods}
\label{sec:monodromy}
\subsection{Hypergeometric connection problem}
The primary period is expressed in terms of a solution
of the Gauss hypergeometric equation with parameters
\begin{equation}
 a=2s_3,\qquad
 b_0=1-2s_1,\qquad
 c=2\sigma.
 \label{eq:hyper-parameters}
\end{equation}
A convenient basis around $x=0$ is
\begin{align}
 f_1(x)&={}_2F_1(a,b_0;c;x),\\
 f_2(x)&=x^{1-c}
 {}_2F_1(a-c+1,b_0-c+1;2-c;x).
 \label{eq:hyper-basis}
\end{align}
The two periods in equations (\ref{eq:block-primary}) and (\ref{eq:block-shadow})
are related to this basis by the universal kinematic factor
and beta-function normalizations. For real parameters in the
initial convergence domain, the corresponding single-valued
pairing is Hermitian. Its continuation to complex
weights is understood meromorphically. Since the local
exponents at $x=0$ are $0$ and $1-c$, invariance under
the monodromy around $x=0$ forces the off-diagonal terms
of the pairing to vanish for generic nonresonant parameters.
It is therefore sufficient to determine a diagonal Hermitian
form in the basis $f_1,f_2$.

Near $x=1$, a basis of local solutions can be chosen as
\begin{align}
 g_1(x)
 &={}_2F_1(a,b_0;a+b_0-c+1;1-x),\\
 g_2(x)
 &=(1-x)^{c-a-b_0}
 {}_2F_1(c-a,c-b_0;c-a-b_0+1;1-x).
 \label{eq:hyper-basis-one}
\end{align}
The connection formulas are
\begin{align}
 f_1&=A_1g_1+B_1g_2,\\
 f_2&=A_2g_1+B_2g_2,
 \label{eq:connection-matrix}
\end{align}
where
\begin{align}
 A_1&=
 \frac{\Gamma(c)\Gamma(c-a-b_0)}
 {\Gamma(c-a)\Gamma(c-b_0)},&
 B_1&=
 \frac{\Gamma(c)\Gamma(a+b_0-c)}
 {\Gamma(a)\Gamma(b_0)},\\
 A_2&=
 \frac{\Gamma(2-c)\Gamma(c-a-b_0)}
 {\Gamma(1-a)\Gamma(1-b_0)},&
 B_2&=
 \frac{\Gamma(2-c)\Gamma(a+b_0-c)}
 {\Gamma(a-c+1)\Gamma(b_0-c+1)}.
 \label{eq:connection-coefficients}
\end{align}

A diagonal sesquilinear form
\begin{equation}
 \mathcal P(x,\bar x)
 =K_1 f_1(x)f_1(\bar x)
 +K_2 f_2(x)f_2(\bar x)
 \label{eq:diagonal-pairing}
\end{equation}
is single-valued around $x=1$ if the mixed terms cancel,
namely
\begin{equation}
 K_1A_1B_1+K_2A_2B_2=0.
 \label{eq:monodromy-condition}
\end{equation}
Thus
\begin{equation}
 \frac{K_2}{K_1}
 =-\frac{A_1B_1}{A_2B_2}.
 \label{eq:K-ratio}
\end{equation}
Using (\ref{eq:hyper-parameters}) and (\ref{eq:connection-coefficients}),
and the gamma reflection identities gives
\begin{equation}
 -\frac{A_1B_1}{A_2B_2}
 =\frac{C_{\widetilde\Delta}}{C_\Delta}.
 \label{eq:monodromy-ratio}
\end{equation}
A detailed reduction is given in appendix \ref{app:monodromy}.

\subsection{Absolute normalization from the complex screening integral}
The relative coefficient in eq.~(\ref{eq:monodromy-ratio}) follows
from monodromy. The absolute coefficients can also be fixed
directly from the original complex screening integral, without
importing their normalization from the DOZZ calculation.
In the conformal frame (\ref{eq:canonical-frame}), strip off
the external kinematic factor and define
\begin{equation}
 \mathcal J(x,\bar x)
 :=\int_{\mathbb C}\dd^2w\,
 |w|^{-4s_4}|w-x|^{-4s_3}|1-w|^{-4s_2}.
 \label{eq:complex-screening-J}
\end{equation}
With the notation of eq.~(\ref{eq:one-screen-integral}), the full
screening integral in this frame is
\begin{equation}
 \mathcal I_{\mathrm{scr}}(x,\bar x)
 =\mathcal K_b(x,\bar x)\mathcal J(x,\bar x).
 \label{eq:screening-J-factorization}
\end{equation}

The integrand factorizes into a holomorphic screening
differential and its antiholomorphic counterpart. Consequently,
the complex-plane integral defines a bilinear pairing of the
corresponding chiral period spaces. Single-valuedness constrains
this pairing through the monodromy of the periods, while its
absolute normalization is fixed by the asymptotic behaviour
of the original plane integral.

We use the standard complex beta integral
\begin{equation}
 \int_{\mathbb C}\dd^2z\,
 |z|^{2a-2}|1-z|^{2c-2}
 =
 \pi\frac{\gamma(a)\gamma(c)}{\gamma(a+c)},
 \qquad
 0<\Re a,\Re c,\quad 0<\Re(a+c)<1,
 \label{eq:complex-beta}
\end{equation}
initially in its domain of absolute convergence. As $x\to0$,
the region with $w$ fixed gives the coefficient
\begin{equation}
 \pi\frac{\gamma(1-2\sigma)\gamma(1-2s_2)}
 {\gamma(2s_1)}
 =C_\Delta,
 \label{eq:complex-beta-primary}
\end{equation}
whereas the region $w=xu$ gives the coefficient of
$|x|^{2(1-2\sigma)}$,
\begin{equation}
 \pi\frac{\gamma(1-2s_4)\gamma(1-2s_3)}
 {\gamma(2-2\sigma)}
 =C_{\widetilde\Delta}.
 \label{eq:complex-beta-shadow}
\end{equation}
Here we used $s_1+s_2=1-\sigma$ and the reflection identity
$\gamma(z)\gamma(1-z)=1$. Thus
\begin{equation}
 \mathcal J(x,\bar x)
 =C_\Delta
 +C_{\widetilde\Delta}|x|^{2(1-2\sigma)}
 +\text{higher OPE terms},
 \label{eq:complex-beta-asymptotics}
\end{equation}
with the two descendant series generated by the corresponding
periods. The two beta integrals in
eqs.~(\ref{eq:complex-beta-primary}) and (\ref{eq:complex-beta-shadow})
have complementary convergence domains, separated by
$\Re\sigma=1/2$. They are evaluated in their respective
domains and then continued meromorphically to generic
external weights. The full plane integral itself is
absolutely convergent in the initial domain
(\ref{eq:convergence-domain}). Restoring the kinematic factor
(\ref{eq:kinematic-prefactor}), the two leading powers in
eq.~(\ref{eq:complex-beta-asymptotics}) are precisely those
of the two normalized blocks in
eqs.~(\ref{eq:block-primary}) and (\ref{eq:block-shadow}). This fixes both
absolute coefficients directly from the screening integral.
The exact DOZZ residues provide an independent spectral check.

With the period normalization in
eqs.~(\ref{eq:Iprimary-hypergeom}) and (\ref{eq:Ishadow-hypergeom}),
the coefficients are therefore $K_1=C_\Delta$ and
$K_2=C_{\widetilde\Delta}$. Consequently, the one-screening
scalar integral has the exact pairing
\begin{equation}
 \begin{aligned}
 \mathcal I_{\mathrm{scr}}(x,\bar x)
 ={}&
 C_\Delta\,
 \mathcal F_\sigma^{(b)}(x)
 \mathcal F_\sigma^{(b)}(\bar x)
 \\[2pt]
 &+
 C_{\widetilde\Delta}\,
 \mathcal F_{1-\sigma}^{(b)}(x)
 \mathcal F_{1-\sigma}^{(b)}(\bar x).
 \end{aligned}
 \label{eq:screening-pairing}
\end{equation}
The $b$ dependence in (\ref{eq:screening-pairing}) resides
in the universal kinematic factors and in the two finite-$b$
Virasoro blocks. The relative coefficients remain the STZ
gamma-function coefficients because the screening exponents
are $-4s_i$, independent of $b$.

\paragraph{Interpretation of the pairing.}
The pairing (\ref{eq:screening-pairing}) is the single-valued
completion of the two chiral screening periods. It is not
an assumption that the full Liouville spectral integral has
only two terms. Rather, it is the monodromy-invariant
decomposition of the residue of that integral at the selected
screening divisor. Their absolute normalizations follow from
the complex beta integrals, while their relative ratio is
independently reproduced by the hypergeometric connection
problem; the exact DOZZ residues then match the screening
result.

\subsection{Large-central-charge limit and recovery of the STZ decomposition}
\label{sec:classical}
Taking $b\to0$ at fixed $s_i$ gives
\begin{equation}
 h_i\to s_i,\qquad
 h_\sigma\to\sigma,\qquad
 h_{1-\sigma}\to1-\sigma,
 \qquad
 \cL\to\infty.
 \label{eq:classical-weights}
\end{equation}
The primary block becomes
\begin{align}
 \mathcal F_\sigma^{(b)}(x)
 &\longrightarrow
 {}_2F_1(2s_3,1-2s_1;2\sigma;x)
 \nonumber\\
 &=
 {}_2F_1(\sigma+s_{34},\sigma-s_{12};2\sigma;x),
 \label{eq:STZ-primary-limit}
\end{align}
where we used $2s_3=\sigma+s_{34}$ and
$1-2s_1=\sigma-s_{12}$. Similarly,
\begin{align}
 \mathcal F_{1-\sigma}^{(b)}(x)
 &\longrightarrow
 x^{1-2\sigma}
 {}_2F_1(2s_2,1-2s_4;2-2\sigma;x)
 \nonumber\\
 &=
 x^{1-2\sigma}
 {}_2F_1(1-\sigma-s_{12},1-\sigma+s_{34};
 2-2\sigma;x).
 \label{eq:STZ-shadow-limit}
\end{align}
These are precisely the two holomorphic global conformal
blocks appearing in the STZ one-screening decomposition,
in the canonical frame (\ref{eq:canonical-frame}).

For later use, we denote the corresponding products of
holomorphic and antiholomorphic global blocks by
\begin{align}
 \mathcal G_\sigma^{(0)}(x,\bar x)
 :={}&
 {}_2F_1(2s_3,1-2s_1;2\sigma;x)
 \nonumber\\
 &\times
 {}_2F_1(2s_3,1-2s_1;2\sigma;\bar x),
 \\
 \mathcal G_{1-\sigma}^{(0)}(x,\bar x)
 :={}&
 x^{1-2\sigma}\bar x^{1-2\sigma}
 \nonumber\\
 &\times
 {}_2F_1(2s_2,1-2s_4;2-2\sigma;x)
 \nonumber\\
 &\times
 {}_2F_1(2s_2,1-2s_4;2-2\sigma;\bar x).
 \label{eq:global-block-pairings}
\end{align}
The parameters $s_i$ are kept the same in the holomorphic
and antiholomorphic factors. The coefficients of the two
global-block products are $C_\Delta$ and
$C_{\widetilde\Delta}$, respectively. In combination with
eq.~(\ref{eq:main-res-limit}), this yields
\begin{equation}
 \lim_{b\to0}\left[
 -\frac{1}{\widetilde\mu}
 \lim_{\eps\to0}\eps G_b^{\mathrm{cont}}
 \right]
 =
 C_\Delta\mathcal G_\sigma^{(0)}(x,\bar x)
 +C_{\widetilde\Delta}
 \mathcal G_{1-\sigma}^{(0)}(x,\bar x).
 \label{eq:STZ-recovered}
\end{equation}
The order of limits is important: first take the residue
at the exact screening divisor for finite $b$, and only
then take $b\to0$.

\section{Relation to fixed-weight continuation and to celestial amplitudes}
\label{sec:discussion}
\subsection{Resonance-preserving and fixed-weight trajectories}
The construction above follows the exact resonant trajectory
\begin{equation}
 \alpha_i=bs_i,\qquad \sum_i s_i=1,
 \label{eq:resonant-trajectory}
\end{equation}
so the screening condition is preserved for every $b$. The
external conformal weights vary according to
$h_i=s_i+b^2s_i(1-s_i)$, and the two internal weights vary
as in eqs.~(\ref{eq:h-primary}) and (\ref{eq:h-shadow}). This is the trajectory
selected by the exact zero-mode residue.

The companion paper \cite{Companion} studies a different
question: it keeps selected conformal weights fixed as $b$
varies. Introducing
\begin{equation}
 h_b(\rho):=\rho+b^2\rho(1-\rho),
 \qquad h_b(\rho_b(s))=s,
 \label{eq:fixed-weight-map}
\end{equation}
this prescription uses the inverse map
\begin{equation}
 \rho_b(s)=s-b^2s(1-s)+O(b^4).
 \label{eq:fixed-weight-inverse}
\end{equation}
Consequently, using $\sum_i s_i=1$, we obtain
\begin{equation}
 \sum_{i=1}^4\rho_b(s_i)
 =
 1-b^2\sum_{i=1}^4s_i(1-s_i)+O(b^4).
 \label{eq:fixed-weight-charge-sum}
\end{equation}
For the corresponding Liouville momenta
$\alpha_i=b\rho_b(s_i)$, this gives
\begin{equation}
 \sum_{i=1}^4\alpha_i
 =
 b-b^3\sum_{i=1}^4s_i(1-s_i)+O(b^5).
 \label{eq:fixed-weight-momentum-sum}
\end{equation}
Thus, for generic external weights, the fixed-weight
trajectory leaves the one-screening divisor at order $b^2$
in the rescaled charge sum. Equivalently, the sum of the
Liouville momenta departs from the resonance condition
$\sum_i\alpha_i=b$ at order $b^3$. The pole-stripped
coefficient introduced in the companion paper is a
trajectory-dependent continuation of one reduced family;
it is not the exact residue coefficient derived here.
There is no contradiction between the two results. They
correspond to different paths in the parameter space of the
exact DOZZ function:
\begin{center}
\begin{tabular}{P{0.25\textwidth}P{0.31\textwidth}P{0.31\textwidth}}
\toprule
 & Resonance-preserving continuation (this paper)
 & Fixed-weight continuation (companion paper)\\
\midrule
External data
 & $\rho_i=s_i$
 & $\rho_i=\rho_b(s_i)$\\
Screening divisor
 & Preserved exactly
 & Left at $O(b^2)$ in the rescaled charge sum\\
Internal representations
 & $b\sigma$, $b(1-\sigma)$
 & One selected fixed-weight representation\\
Output
 & Residue of the exact spectral correlator
 & Conditional pole-stripped family contribution\\
\bottomrule
\end{tabular}
\end{center}
The two paths therefore describe distinct finite-$b$ questions:
the resonance-preserving path gives the exact two-family
residue, whereas the fixed-weight path probes an off-resonance
continuation of a selected family. Although they agree in
the classical limit, their finite-$b$ coefficients should
not be identified.

\subsection{\texorpdfstring{Connection with the fixed-$\sigma$ three-gluon prescription and the companion work}{Connection with the fixed-sigma three-gluon prescription and the companion work}}
\label{subsec:three-gluon-and-letter}
The resonance-preserving trajectory used in the present
four-point problem shares the fixed-light-parameter
organization of the prescription developed in our
three-gluon construction \cite{Biskowski}. This relation
is useful because it identifies a common choice of
finite-$b$ Liouville variables, while also making clear
what is and is not implied by the four-point neutrality
condition.

For a light Liouville primary we write
\begin{equation}
 V_{b\sigma}=\exp(2b\sigma\phi),
 \qquad
 h_b(\sigma)=\sigma+b^2\sigma(1-\sigma).
 \label{eq:threegluon-light-weight}
\end{equation}
In the three-gluon construction, the fixed-$\sigma$
prescription keeps the light Liouville parameters
\begin{equation}
 \sigma_+=\frac{\Delta-1}{2},
 \qquad
 \sigma_-=\frac{\Delta+1}{2}
 \label{eq:threegluon-sigma-delta}
\end{equation}
fixed as $b$ varies. The Liouville weights consequently
acquire the corrections
\begin{equation}
 h_b(\sigma_\pm)
 =\frac{\Delta\mp1}{2}
 +b^2\sigma_\pm(1-\sigma_\pm).
 \label{eq:threegluon-fixed-sigma-weights}
\end{equation}
Thus the Mellin parameter remains the variable of the
inverse Mellin transform, whereas the conformal weights
of the dressed operators are $b$ dependent. This
prescription is a controlled Liouville deformation of
the standard celestial construction; at finite $b$ it
is not a celestial CFT correlator with the undeformed
standard celestial weights.

The relation to the STZ finite-$b$ parametrization follows
by comparing the two descriptions at a common value of
the Liouville parameter. If $\widehat\Delta$ denotes the
Mellin dimension in the STZ parametrization and $\Delta$
the one in the fixed-$\sigma$ parametrization, then
\begin{equation}
 \widehat\Delta
 =2h_b(\sigma_\pm)\pm1
 =\Delta+2b^2\sigma_\pm(1-\sigma_\pm).
 \label{eq:threegluon-mellin-reparam}
\end{equation}
Equivalently, at fixed $\widehat\Delta$ the STZ light
parameter follows the inverse trajectory
\begin{equation}
 \sigma_\pm^{\mathrm{STZ}}(b)
 =\sigma_{\pm,0}
 -b^2\sigma_{\pm,0}(1-\sigma_{\pm,0})
 +\mathcal O(b^4),
 \qquad
 \sigma_{\pm,0}=\frac{\widehat\Delta\mp1}{2}.
 \label{eq:threegluon-STZ-inverse}
\end{equation}
The induced change of Mellin variable also acts on the
measure and on the Mellin kernel. In the notation of
\cite{Biskowski}, it is represented, to first order in
$b^2$, by
\begin{equation}
 \mathcal R_\pm
 =f_\pm(\Delta)\partial_\Delta
 +f_\pm'(\Delta)
 -f_\pm(\Delta)\log\frac{\omega}{M},
 \qquad
 f_\pm(\Delta)=2\sigma_\pm(\Delta)
 \bigl[1-\sigma_\pm(\Delta)\bigr].
 \label{eq:threegluon-reparam-operator}
\end{equation}
Using eq.~(\ref{eq:threegluon-sigma-delta}), the two
helicity-dependent functions can also be written as
\begin{equation}
 \begin{aligned}
 f_+(\Delta)&=\frac{(\Delta-1)(3-\Delta)}{2},\\
 f_-(\Delta)&=\frac{1-\Delta^2}{2}.
 \end{aligned}
 \label{eq:threegluon-fpm-explicit}
\end{equation}
For a single external leg, $\mathcal R_\pm$ describes
the contribution associated with its helicity. For the
full three-gluon Mellin integrand, the corresponding
operator is the sum of these contributions over the
three external legs, with the appropriate
helicity-dependent function assigned to each leg.
This operator is the kinematical effect of the Mellin
reparametrization; it is not an additional dynamical
interaction. In particular, the three-gluon analysis
does not identify the resulting subleading Liouville
term by itself with a Yang--Mills loop amplitude.

The four-point resonance-preserving trajectory has the
same fixed-light-parameter organization, now subject
to the additional constraint
\begin{equation}
 \alpha_i=bs_i,
 \qquad
 \sum_{i=1}^4s_i=1.
 \label{eq:fourpoint-fixed-light-parameters}
\end{equation}
The constraint is precisely what keeps the one-dual-screening
divisor satisfied for every $b$. Thus the four-point
calculation supplies an independent structural motivation
for keeping the light Liouville parameters fixed: in this
sector that choice preserves the exact zero-mode resonance
and produces the two-family residue. The three-point
construction has no analogous four-operator neutrality
condition, so the four-point result does not by itself
prove uniqueness of the three-point prescription. It
does, however, show that the same choice of Liouville
variables is naturally selected when the one-screening
condition is imposed.

The companion paper \cite{Companion} studies the
complementary path. It keeps the selected conformal
weights fixed and therefore uses the inverse map
$\rho_b(s)$ on each external leg. This is the
fixed-celestial-weight organization corresponding, at
the level of the individual light Liouville parameter,
to the STZ parametrization in
eq.~(\ref{eq:threegluon-STZ-inverse}). In the four-point
problem, this path leaves the one-screening divisor
at order $b^2$ in the rescaled charge sum and does not
by itself produce the exact two-family residue.
Instead, it defines a conditional pole-stripped
continuation of one selected family. Thus the present
paper and the companion paper address distinct
finite-$b$ paths with a common classical limit. A
detailed comparison of the corresponding
Virasoro-block expansions is given in the
companion paper.

\subsection{Implications for celestial Yang--Mills amplitudes}
The STZ construction relates a scalar part of celestial
Yang--Mills amplitudes to Liouville correlators in a
dilaton background \cite{STZ}. A separate analysis of
three-point amplitudes proposed a relation between the
Liouville parameter and the Yang--Mills coupling,
schematically
\begin{equation}
 b^2\sim\frac{\beta_0g^2(M)}{8\pi^2},
 \label{eq:possible-loop-map}
\end{equation}
and associated subleading Liouville terms with logarithms
of momentum invariants after inverse Mellin transformation
\cite{STZYM}. That identification was presented as
provisional, and we do not use it as an input here.

The result of this paper provides a sharper mathematical
starting point for testing such a relation in the
four-point sector. At the exact one-screening resonance,
both classical STZ families have finite-$b$ Virasoro
completions, and their coefficients are fixed by exact
DOZZ residues. The finite-$b$ dependence is not inserted
by hand. A subsequent celestial analysis can inverse-Mellin
transform the complete sewn object, including the current
sector, the regular part of the spectral integral, and
any additional discrete residues generated by analytic
continuation, and compare the resulting energy and angular
logarithms with perturbative Yang--Mills amplitudes.

The present residue calculation does not perform that
inverse Mellin transform. In particular, it does not
identify the logarithms of a single chiral block or of
the singular residue with the complete one-loop logarithms
of a bulk amplitude. Such an identification requires the
full celestial current correlator, the remaining spectral
contribution, and the correct normalization of the
external operators. We regard the present result as a
necessary structural step rather than a completed
amplitude-level matching.

\subsection{Channel transformations and the remainder of the spectral integral}
The one-screening residue is represented by a single-valued
complex integral, and the pairing
(\ref{eq:screening-pairing}) is invariant under analytic
continuation around the punctures. Its transformations
between channel bases are therefore controlled by the
hypergeometric connection matrix. This provides a direct
check that the two chiral periods combine into a
single-valued function.

The result should not be confused with a derivation of the
full Liouville fusion kernel.\footnote{The corresponding 
Liouville fusion transformations
were constructed in the bootstrap framework of
Ponsot and Teschner \cite{PonsotTeschner}.}
Away from the one-screening
divisor the continuous spectrum is present, and the exact
correlator is assembled from an integral over all
normalizable internal momenta. Under continuation to
light external momenta, other discrete residues may also
occur. The exact crossing symmetry of the complete
Liouville correlator constrains the combined contribution
of the deformed contour and all residues generated by
analytic continuation. The isolated two-family
contribution obtained here is only the singular coefficient
at the selected screening divisor and does not by itself
provide the full crossing-symmetric decomposition of the
correlator. Our result identifies this singular coefficient
and its finite-$b$ conformal block decomposition.

\section{Conclusions and outlook}
\label{sec:conclusions}
We have studied the analytic continuation of the exact
quantum Liouville four-point spectral representation to
the one-dual-screening divisor
$\sum_i\alpha_i=Q-b^{-1}=b$, with light external momenta
$\alpha_i=bs_i$ and $\sum_i s_i=1$. The pole lattice of
the two DOZZ factors produces two inequivalent reflection
orbits of pinching pairs. Their internal representatives
are $\alpha=b\sigma$ and $\alpha=b(1-\sigma)$. In the
shadow pinch, the ratio of reflection amplitudes tends
to unity as the two pole positions coalesce, so the
reflection amplitude drops out of the leading singular
coefficient. The resonant DOZZ residues entering the two
pinches are $-\widetilde\mu C_\Delta$ and
$-\widetilde\mu C_{\widetilde\Delta}$, respectively.

The same resonant coefficient admits a direct
Coulomb-gas representation in terms of a single dual
screening insertion. Combining the spectral result with
the one-screening construction gives
\begin{equation}
 \lim_{\eps\to0}\eps G_b^{\mathrm{cont}}
 =-\widetilde\mu\,\mathcal I_{\mathrm{scr}},
 \label{eq:conclusions-screening-residue}
\end{equation}
where $\mathcal I_{\mathrm{scr}}$ denotes the complex
screening integral with the external kinematic
prefactor included. Its two independent chiral periods
can be evaluated explicitly as solutions of the Gauss
hypergeometric equation. After restoring the external
kinematic prefactor, these periods are identified with
exact finite-$b$ Virasoro blocks having internal weights
$\sigma+b^2\sigma(1-\sigma)$ and
$1-\sigma+b^2\sigma(1-\sigma)$. Their monodromy-invariant
pairing has precisely the two STZ coefficients. Taking
the large-central-charge limit reproduces the two global
conformal families found by STZ.

The main result is a statement about the residue of the
analytically continued correlator at a particular
resonance. It is not a claim that the full continued
Liouville four-point function consists of only two
discrete blocks, nor that the light internal
representations become normalizable states. The full
correlator retains the deformed continuous-spectrum
contribution and may contain further discrete residues
generated by the analytic continuation. Under the
genericity and contour-separation assumptions of
theorem \ref{thm:main}, these additional contributions are
regular at the selected divisor and do not alter the
singular coefficient derived here. Establishing the
global continuation path and its complete set of
residues, deriving the corresponding fusion-kernel
description, and sewing the current sector required
for a celestial Yang--Mills amplitude are natural
next steps.

The result also clarifies the relation to the companion
paper \cite{Companion}, which studies the fixed-weight
off-resonance trajectory. The exact resonance-preserving
trajectory considered here and the fixed-weight
off-resonance trajectory studied in the companion paper
are distinct finite-$b$ continuations. The former preserves
the one-screening divisor exactly and yields the exact
two-family residue, whereas the latter leaves this divisor
and studies a conditional continuation of one selected
family. Together, the present paper and the companion
paper provide complementary finite-$b$ continuations
of the STZ structure, selected by different constraints
on the external conformal data and sharing the same
classical limit.

\appendix
\numberwithin{equation}{section}

\section{Exact DOZZ formula and its pole lattice}
\label{app:dozz}

In the light parametrization
$\alpha_i=b\rho_i$, with
$S=\rho_1+\rho_2+\rho_3$ and
$r_i=S-2\rho_i$, the exact DOZZ constant in the
convention used throughout this paper is
\begin{align}
 C(b\rho_1,b\rho_2,b\rho_3)
 ={}&\frac{\pi\widetilde\mu\gamma(b^{-2})}{b^5}
 \left[\pi\mu\gamma(b^2)b^{-2b^2}\right]^{1-S}
 \gamma(S-1-b^{-2})\nonumber\\
 &\times
 b^2\frac{\Upsilon_b'(0)\prod_{i=1}^3
 \Upsilon_b(2b\rho_i)}
 {\Upsilon_b(b(S-1))\prod_{i=1}^3
 \Upsilon_b(br_i)}.
 \label{eq:DOZZ-full-light}
\end{align}
This is an exact rearrangement of the DOZZ formula,
not a small-$b$ approximation. It follows from the
standard DOZZ expression and the duality relation
(\ref{eq:dual-mu}); see also Ref.~\cite{OurDOZZ}.

The zero lattice of $\Upsilon_b$ is given in
eq.~(\ref{eq:ups-zero-lattice}). To see how it generates
the pole sequences of the spectral integrand, consider
first $C(\alpha_1,\alpha_2,\alpha)$ and write
$\alpha_{12}=\alpha_1+\alpha_2$.
The two denominator factors involving the sum
$\alpha_{12}$,
\[
 \Upsilon_b(\alpha_{12}+\alpha-Q),
 \qquad
 \Upsilon_b(\alpha_{12}-\alpha),
\]
generate four sum-type pole sequences. The zeros at
$-\lambda_{mn}$ give
\begin{equation}
 \alpha=\alpha_{12}+\lambda_{mn},
 \qquad
 \alpha=Q-\alpha_{12}-\lambda_{mn},
\end{equation}
whereas the zeros at $Q+\lambda_{mn}$ give their
second reflection orbit. Collecting all four sequences,
we obtain
\begin{equation}
 \begin{aligned}
 \alpha&=\alpha_{12}+\lambda_{mn},
 &\alpha&=Q-\alpha_{12}-\lambda_{mn},\\
 \alpha&=\alpha_{12}-Q-\lambda_{mn},
 &\alpha&=2Q-\alpha_{12}+\lambda_{mn}.
 \end{aligned}
 \label{eq:first-pole-families_A}
\end{equation}
The first row forms one reflection orbit under
$\alpha\mapsto Q-\alpha$, while the second row forms
a second reflection orbit. The latter must not be
silently omitted when the full pole lattice is discussed.

The remaining two denominator factors,
\[
 \Upsilon_b(\alpha_2+\alpha-\alpha_1),
 \qquad
 \Upsilon_b(\alpha+\alpha_1-\alpha_2),
\]
give the four pair-difference sequences
\begin{equation}
 \begin{aligned}
 \alpha&=\alpha_1-\alpha_2-\lambda_{mn},
 &\alpha&=Q+\alpha_1-\alpha_2+\lambda_{mn},\\
 \alpha&=\alpha_2-\alpha_1-\lambda_{mn},
 &\alpha&=Q+\alpha_2-\alpha_1+\lambda_{mn}.
 \end{aligned}
 \label{eq:first-difference-poles_A}
\end{equation}

For the second DOZZ factor
$C(Q-\alpha,\alpha_3,\alpha_4)$, the corresponding
four sum-type sequences are
\begin{equation}
 \begin{aligned}
 \alpha&=\alpha_{34}+\lambda_{mn},
 &\alpha&=Q-\alpha_{34}-\lambda_{mn},\\
 \alpha&=\alpha_{34}-Q-\lambda_{mn},
 &\alpha&=2Q-\alpha_{34}+\lambda_{mn},
 \end{aligned}
 \label{eq:second-pole-families_A}
\end{equation}
where $\alpha_{34}=\alpha_3+\alpha_4$. Its pair-difference
denominators give
\begin{equation}
 \begin{aligned}
 \alpha&=\alpha_3-\alpha_4-\lambda_{mn},
 &\alpha&=Q+\alpha_3-\alpha_4+\lambda_{mn},\\
 \alpha&=\alpha_4-\alpha_3-\lambda_{mn},
 &\alpha&=Q+\alpha_4-\alpha_3+\lambda_{mn}.
 \end{aligned}
 \label{eq:second-difference-poles_A}
\end{equation}

For generic external momenta on the one-screening divisor,
a collision involving one of the pair-difference families
requires an additional affine relation among the $s_i$.
Such collisions can therefore occur only on
lower-dimensional subloci and do not contribute to
the generic one-screening pinch considered here.

The full spectral integrand also contains fixed Kac poles
of its Virasoro block. Their locations and their role in
the analytic continuation are discussed in section
\ref{sec:poles}. A global continuation must track all
these families. For the local singularity at
$\sum_i\alpha_i=b$, the only opposite-side DOZZ pinches
for generic external momenta are those classified
in section \ref{sec:poles}. Additional same-side coincidences
do not trap the transported contour, and generic Kac
poles do not coincide with the selected pinch points.

\section{Hypergeometric period integrals}
\label{app:periods}

We record the Euler integral used for both periods:
\begin{equation}
 {}_2F_1(A,B;C;x)
 =\frac{\Gamma(C)}{\Gamma(B)\Gamma(C-B)}
 \int_0^1\dd t\,
 t^{B-1}(1-t)^{C-B-1}(1-xt)^{-A},
 \label{eq:Euler-hypergeom}
\end{equation}
initially for $\Re C>\Re B>0$ and $0<x<1$,
and then by analytic continuation.

The open Euler intervals used in the main text are
representatives of twisted cycles. To make this relation
explicit, consider a multivalued differential
\[
 t^{a-1}(1-t)^{b-1}f(t)\dd t
\]
and the standard Pochhammer commutator contour
$\mathcal P_{0,1}$. We choose its orientation so that
\begin{equation}
 \begin{aligned}
 \int_{\mathcal P_{0,1}}
 t^{a-1}(1-t)^{b-1}f(t)\dd t
 ={}&
 (1-{\rm e}^{2\pi\ii a})
 (1-{\rm e}^{2\pi\ii b})\\
 &\times
 \int_0^1t^{a-1}(1-t)^{b-1}f(t)\dd t.
 \end{aligned}
 \label{eq:pochhammer-euler}
\end{equation}
Here $f(t)$ is assumed to be single-valued and
holomorphic in a neighbourhood of the deformation
region, with no additional singularity crossed when
the Pochhammer contour is deformed to the two banks
of the interval $(0,1)$. The branches of the
multivalued factors are fixed by continuation from
$0<t<1$. The identity is initially understood where
the interval integral converges and then extended
by analytic continuation.

In the present problem, the primary period corresponds
to
\[
 (a,b)=(1-2s_1,1-2s_2),
 \qquad
 f(t)=(1-xt)^{-2s_3},
\]
whereas the shadow period corresponds to
\[
 (a,b)=(1-2s_4,1-2s_3),
 \qquad
 f(t)=(1-xt)^{-2s_2},
\]
after the substitution $w=xt$. For $0<x<1$, the
additional branch point of each function $f(t)$ lies
at $t=1/x>1$. The Pochhammer contours can therefore
be chosen so that no additional singularity is crossed.

The left-hand side of eq.~(\ref{eq:pochhammer-euler})
is a closed twisted cycle in the local system of
branches. Consequently, the integral of the total
derivative appearing in the screening-current Ward
identity has no boundary contribution. The two
monodromy factors in eq.~(\ref{eq:pochhammer-euler})
are nonzero for generic parameters. Dividing by them
gives precisely the Euler-interval normalization used
in the main text. This justifies the use of the two
periods as screening intertwiners without treating the
bare open intervals themselves as closed screening
contours.

Applying the Euler representation to the substitutions
used in the main text reproduces
(\ref{eq:Iprimary-hypergeom}) and (\ref{eq:Ishadow-hypergeom}).
The corresponding beta-function factors are removed
in the unit-leading-coefficient normalization of the
conformal blocks. The branches of all powers appearing
in (\ref{eq:block-primary}) and (\ref{eq:block-shadow}) are fixed
by their values on $0<x<1$ and then continued
analytically along specified paths in the punctured
sphere.

\section{Monodromy coefficient ratio}
\label{app:monodromy}

Let
\[
 a=2s_3,\qquad
 b_0=1-2s_1,\qquad
 c=2\sigma.
\]
The connection coefficients are given in
eq.~(\ref{eq:connection-coefficients}). From
eq.~(\ref{eq:K-ratio}), we have
\begin{align}
 -\frac{A_1B_1}{A_2B_2}
 ={}&
 -\frac{\Gamma(c)^2}{\Gamma(2-c)^2}
 \frac{
 \Gamma(1-a)\Gamma(1-b_0)
 \Gamma(a-c+1)\Gamma(b_0-c+1)}
 {
 \Gamma(c-a)\Gamma(c-b_0)
 \Gamma(a)\Gamma(b_0)}.
 \label{eq:ratio-expanded}
\end{align}
Using
\begin{align}
 c&=2(s_3+s_4),
 &a&=2s_3,
 &b_0&=1-2s_1,\nonumber\\
 c-a&=2s_4,
 &c-b_0&=1-2s_2,
 &2-c&=2(1-\sigma),\nonumber\\
 1-a&=1-2s_3,
 &1-b_0&=2s_1,\nonumber\\
 a-c+1&=1-2s_4,
 &b_0-c+1&=2s_2,
\end{align}
we obtain
\begin{align}
 -\frac{A_1B_1}{A_2B_2}
 ={}&
 -\frac{\Gamma(2\sigma)^2}
 {\Gamma(2-2\sigma)^2}
 \frac{
 \Gamma(1-2s_3)\Gamma(2s_1)
 \Gamma(1-2s_4)\Gamma(2s_2)}
 {
 \Gamma(2s_4)\Gamma(1-2s_2)
 \Gamma(2s_3)\Gamma(1-2s_1)}.
 \label{eq:ratio-substituted}
\end{align}

The remaining factor involving $\sigma$ can be
rewritten using the gamma-function recurrence relation:
\begin{equation}
 \frac{\Gamma(2\sigma-1)\Gamma(2\sigma)}
 {\Gamma(2-2\sigma)\Gamma(1-2\sigma)}
 =
 -\frac{\Gamma(2\sigma)^2}
 {\Gamma(2-2\sigma)^2}.
 \label{eq:gamma-recurrence-sigma}
\end{equation}
Indeed, this follows directly from
$\Gamma(z+1)=z\Gamma(z)$, applied to
$z=2\sigma-1$ and $z=1-2\sigma$.

Consequently,
\begin{equation}
 \begin{aligned}
 -\frac{A_1B_1}{A_2B_2}
 ={}&
 \frac{
 \Gamma(1-2s_3)\Gamma(1-2s_4)
 \Gamma(2\sigma-1)
 \Gamma(2s_1)\Gamma(2s_2)\Gamma(2\sigma)}
 {
 \Gamma(2s_3)\Gamma(2s_4)
 \Gamma(2-2\sigma)
 \Gamma(1-2s_1)\Gamma(1-2s_2)
 \Gamma(1-2\sigma)}
 \\[3pt]
 ={}&
 \frac{C_{\widetilde\Delta}}{C_\Delta}.
 \end{aligned}
 \label{eq:ratio-final}
\end{equation}
This identity is an identity of meromorphic functions
on the constraint surface $\sum_i s_i=1$. It is first
established for generic nonresonant parameters, away
from the poles of the gamma functions, and then
extended by meromorphic continuation.

\section*{Acknowledgements}
This research was funded in whole or in part by the National Science Centre, Poland (NCN), grant number 2023/49/B/ST2/01371. 

\section*{Declaration of generative AI and AI-assisted technologies in the manuscript preparation process}
During the preparation of this manuscript, the author used ChatGPT (OpenAI) to assist with language editing, LaTeX consistency 
checks, and preliminary checks of selected algebraic manipulations. The author has personally verified everything and assumes 
full responsibility for the final content of the manuscript.

\end{document}